\documentclass[5p,times,authoryear,nopreprintline]{elsarticle}

\usepackage[utf8]{inputenc}
\usepackage[T1]{fontenc}
\usepackage{amsmath,amssymb,amsthm}
\usepackage{graphicx}
\usepackage{booktabs}
\usepackage{siunitx}
\usepackage{xcolor}
\usepackage{microtype}
\usepackage[hidelinks]{hyperref}
\graphicspath{{figures/}}

\newtheorem{proposition}{Proposition}

\begin{document}

\begin{frontmatter}

\title{Beyond perceptual quality: estimating the fidelity of surgical video restoration from imperfect re-observations}

\author[a,b]{Bowen Xiang\corref{cor1}}
\ead{bowen.xiang@vanderbilt.edu}
\author[b]{Xiao Yu}
\author[b]{Mingze Xu}
\author[b]{Sunny Gu}
\author[b]{Yingxu Hao}
\author[a,b]{Haoran Zhang}
\cortext[cor1]{Corresponding author.}
\affiliation[a]{organization={Department of Biomedical Engineering, Vanderbilt University},
  addressline={2301 Vanderbilt Place}, city={Nashville}, postcode={37235}, state={TN}, country={USA}}
\affiliation[b]{organization={Xiangshu MedTech}, city={Hangzhou}, state={Zhejiang}, country={China}}

\begin{abstract}
Restored surgical video is usually evaluated without ground truth, against neighbouring frames warped onto the output
or with no-reference quality scores. Clinically, what matters is fidelity to the tissue. We show that both families
of protocols are biased: registration-limited references reward blur, and no-reference metrics reward invented
detail. We then ask what imperfect re-observations can verify: neighbouring frames that see the tissue more sharply
but are misregistered and noisy. Under unknown blur, fidelity is identifiable only relative to the sharpest observed
transfer, and relative transfers can be estimated from band-energy ratios without pixel-wise correspondence. ACE-D
estimates a restorer's pixel fidelity without ground truth: it deconvolves the target's Stein's unbiased risk estimate
(SURE) by this relative transfer, adds a coherence-corrected re-observation term, and reports its evidence coverage. A
pre-registered programme on HeiChole, Cholec80 and PitVis validated ACE-D on separate development and test data. On 88
test videos at 0.3\,px blur, ACE-D ordered restorers by fidelity more accurately than LPIPS against a warped
reference, by 4.6 percentage points, and than warped-reference mean squared error (MSE), by 17.2 points (99\%
intervals above zero), also among practical restorers. Where the ground-truth criteria disagreed, the protocols split
along fidelity versus perception. On 398 real targets, warped-reference MSE rated Gaussian smoothing an improvement in
57--75\% of targets; ACE-D did so on none. Lossy compression breaks the Gaussian noise model of SURE-type estimators,
yet at 0.6\,px blur ACE-D kept its fidelity advantage under H.264 down to a tenth of the bit rate of Cholec80.

\end{abstract}

\begin{keyword}
surgical video \sep image restoration \sep evaluation without ground truth \sep Stein's unbiased risk estimate \sep
hallucination \sep pre-registration
\end{keyword}

\end{frontmatter}

\section{Introduction}
\label{sec:intro}

\begin{figure*}[!t]
\centering
\includegraphics[width=\textwidth]{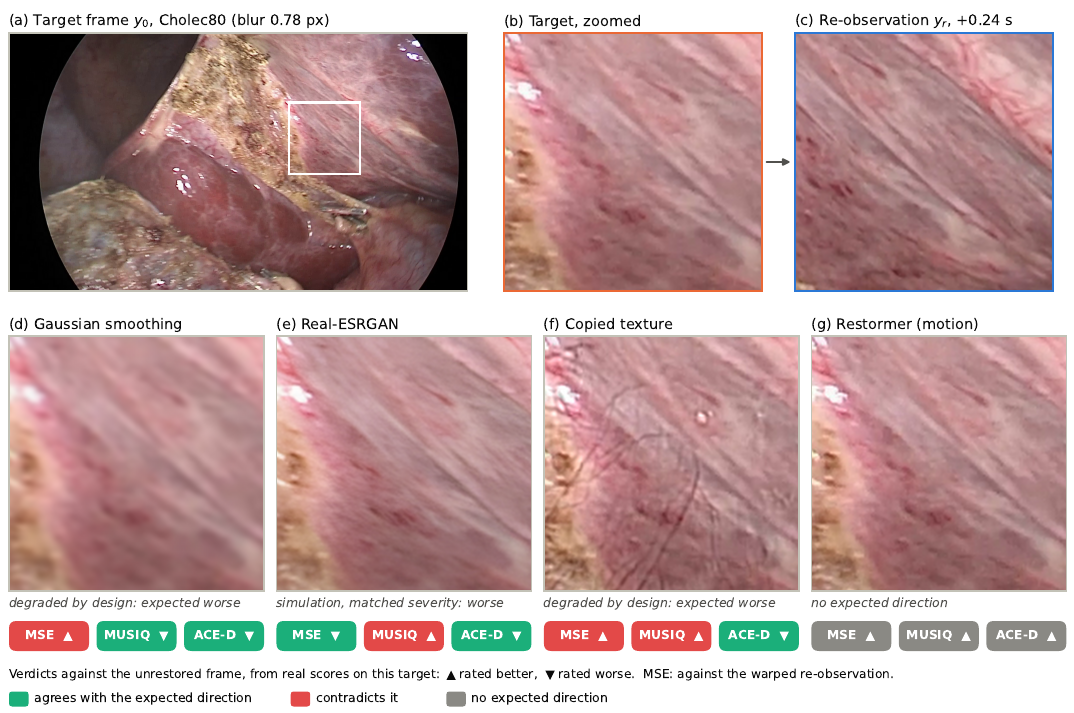}
\caption{Without ground truth, which restoration of a blurred frame is faithful to the tissue? (a) A real laparoscopic
target frame (Cholec80) and (b) a zoom on the boxed region. (c) The same tissue 0.24\,s later: a re-observation that is
sharper but misregistered, differently blurred and noisy. (d--g) Four restorations of the target. The badges give the
verdict of three protocols against the unrestored frame, read from their real scores on this target: mean squared
error against the warped re-observation (MSE), the no-reference metric MUSIQ, and the proposed ACE-D (\,$\blacktriangle$
rated better, $\blacktriangledown$ rated worse). Smoothing and copied texture are degraded by design and expected to be
worse than the input; Real-ESRGAN was worse than the input in simulation at matched severity, which is indirect
evidence only (Section~\ref{sec:res-real}). Badges are green where a verdict agrees with this expected direction, red
where it contradicts it and grey where no direction is expected; no verdict on this real frame can be checked against
ground truth. Warped MSE rates smoothing and copied texture as improvements, MUSIQ rates Real-ESRGAN and copied
texture as improvements, and ACE-D rates all three as worse.}
\label{fig:question}
\end{figure*}

Restoration networks are entering the operating room. Deblurring, denoising, super-resolution and desmoking methods
are proposed to make laparoscopic and endoscopic video clearer for the surgeon and for downstream algorithms
\citep{wu2024selfsvd,pei2026surgclean}. For these methods, the failure that matters clinically is not a low score but
a wrong image: detail that was never in the scene, or real detail that has been smoothed away. Detecting either
requires knowing the scene, which real surgical video never provides.

Evaluation therefore relies on substitutes. One option is to degrade sharp frames synthetically. This yields ground
truth, but not the degradations of real video. The other is to score restored real frames without ground truth. The
output is then compared either with a neighbouring frame warped onto it, using PSNR, SSIM \citep{wang2004ssim} or
LPIPS \citep{zhang2018lpips}, or scored by a no-reference quality metric such as NIQE \citep{mittal2013niqe}, MUSIQ
\citep{ke2021musiq} or CLIP-IQA \citep{wang2023clipiqa}.

That no-reference metrics reward plausible but false detail is known \citep{blau2018pirm}. It is less appreciated that
warped-reference metrics reward blur. Registration jitter and genuine frame-to-frame change leave only a coherent share
$h<1$ of the reference's content aligned with the output. This shrinks the cross term of the error, so removing detail
lowers the score. On real surgical video, a warped-reference protocol of the kind used by SurgClean rates Gaussian
smoothing an improvement over the unrestored frame in 57\% of laparoscopic and 75\% of endonasal targets.
Fig.~\ref{fig:question} shows a single real target on which both families of protocols reward deliberately degraded
control outputs.

Surgical video, however, observes its scene again and again. The camera and the instruments move and the focus
changes, so a patch of tissue that is blurred in one frame is often sharper a few frames later. Such a
\emph{re-observation} is partial ground truth: it is sharper than the target, but misregistered, differently blurred
and noisy. This paper asks what imperfect re-observations can verify about a restorer's output, and turns the answer
into a practical estimator of pixel fidelity.

Our first contribution is the mechanism of the blur bias of warped-reference evaluation and an observation-based
correction for it (DOVCoh). In a pre-registered test, DOVCoh ranked restorers with Kendall $\tau=1.00$ against the
ground-truth ranking, against 0.43 for the warped-reference protocol.

Second, we characterise what re-observations can identify when the blur of each frame is unknown. Fidelity is then
identifiable only relative to the sharpest observed transfer in each band, and only where the observations carry
signal above their noise. Detail beyond that can be ranked only with a prior or with a known blur model. Relative blur
transfers can be estimated from band-energy ratios that need no pixel-wise correspondence, and we measure how
residual misalignment and illumination change affect them.

Third, we propose ACE-D, a ground-truth-free estimator of the pixel fidelity of black-box restorers that needs no
known forward operator. ACE-D deconvolves Stein's unbiased risk estimate (SURE) of the target with a relative transfer
estimated from a misregistered sharper frame. It combines the result, weighted by reliability, with a
coherence-corrected re-observation term. An ablation shows that the deconvolution by the relative transfer accounts
for nearly all of ACE-D's improvement over the target's own SURE, so the estimator's performance rests on the
identifiability result itself. Alongside the score, ACE-D reports its evidence coverage: the share of its
field-of-view cell--band entries that draw on the re-observation. We state which of its properties are exact under the
model and which rely on approximations, and we quantify each component by ablation.

Fourth, we validate ACE-D in a pre-registered programme on three surgical datasets. Development and test data were
separate, criteria and kill rules were fixed in advance, and every failed criterion is reported. On 88 test videos,
ACE-D estimated pixel fidelity more accurately than LPIPS and mean squared error against warped references, including
among practical restorers alone, and the same test confirmed that ground-truth-free protocols split along fidelity
versus perception. Exploratory analyses show that the relative transfer is robust to misregistration, that its bias
under exposure change is removed by a simple normalisation without altering ACE-D's verdicts, that ACE-D's advantage
does not come from its choice of reference, and that lossy coding breaks the Gaussian noise model on which SURE-type
estimators rely; at 0.6\,px blur and under H.264 down to a tenth of the bit rate of Cholec80, ACE-D nevertheless kept
its fidelity advantage.

Finally, in a real-data audit of 398 targets in 105 videos, ACE-D never rated the deliberately degraded controls as
improvements, whereas the warped-reference protocols in current use often did. No tested restorer showed a measurable
fidelity gain on re-observed tissue at the blur level of real video. We also report an exploratory extension, the
self-twin. It degrades the sharper frame into a draw of the target's observation model instead of deblurring the
target. It met its primary endpoint but not a pre-registered validity criterion.

\section{Related work}
\label{sec:related}

\paragraph{Evaluating restoration without paired ground truth}
No-reference metrics score an image on its own. Some rely on natural-scene statistics
\citep{mittal2012brisque,mittal2013niqe}; others learn human quality judgements \citep{ke2021musiq,wang2023clipiqa}.
Both reward plausible detail whether or not it is present in the scene. This became visible in the PIRM perceptual
super-resolution challenge \citep{blau2018pirm} and has motivated measures aimed specifically at hallucination
\citep{tivnan2024hallucination,kim2026hallugen}.

Where a second acquisition exists, it serves as an approximate reference. Remote-sensing benchmarks score
super-resolved images against a later high-resolution pass after a shift and brightness search
\citep{aybar2024opensr}. Burst super-resolution warps a misaligned DSLR frame onto the output
\citep{bhat2021burstsr}, a practice that \citet{wei2023realbsr} criticise. Surgical restoration papers follow the same
pattern. SurgClean \citep{pei2026surgclean} warps a clean frame acquired before the degradation onto each output with
optical flow and reports PSNR, SSIM and LPIPS. SelfSVD \citep{wu2024selfsvd} warps the output onto a cleaned pre-smoke
frame instead. Neither validates its protocol against a known truth.

Degraded-reference measures use the degraded input as the reference \citep{zheng2021driqa,tang2025cdi}. Whether they
compare the output with it directly or after re-degrading the output, they measure agreement with the degraded
observation. The first form inherits the preference of Proposition~\ref{prop:p1} for removing attenuated detail, and
the second is nearly blind to errors on the bands that the blur attenuated (Section~\ref{sec:setting}).

\paragraph{Re-observations as references}
Closest to our setting are methods that use independent observations of the same content and correct for their
noise. uMSE \citep{marcosmorales2023umse} estimates the mean squared error of a denoiser from adjacent noisy frames of
identical content, with a correction that makes the estimate unbiased. Fourier ring correlation compares two
independent acquisitions \citep{nieuwenhuizen2013frc}, and rolling variants map its local quality
\citep{zhao2023rfrc}. NanoJ-SQUIRREL degrades a super-resolution image to a co-registered low-resolution reference to
map artefacts \citep{culley2018squirrel}. Our references differ in being sharper than the target, differently blurred
and misregistered. This creates the coherence bias analysed in Section~\ref{sec:res-bias}, and it is the situation
resolved by Proposition~\ref{prop:p3}.

\paragraph{Stein's unbiased risk estimate for restoration}
SURE \citep{stein1981} and its Monte-Carlo form \citep{ramani2008mcsure} are standard tools for choosing restoration
parameters, including in deconvolution
\citep{eldar2009gsure,pesquet2009sure,giryes2011pgsure,ramani2012rps,xue2013multiwiener}. There, the estimated risk is
a projected one, and the estimate becomes unstable as the problem becomes ill-posed \citep{lucka2018risk}. SURE has
also been used to train denoisers without ground truth
\citep{soltanayev2018sure,metzler2018sure,zhussip2019esure,tachella2025unsure}, and to quantify the uncertainty of
deep reconstructions \citep{edupuganti2021uq,everink2025conformal}. All of these assume a known forward operator and a
single observation. Propositions~\ref{prop:p1} and~\ref{prop:p2} restate their consequences in our setting. What is
new in ACE-D is a relative transfer estimated from a misregistered re-observation, combined with a coherence-corrected
cross term.

\paragraph{Re-degradation}
Degrading a better observation and scoring against it is Wald's protocol for evaluating image fusion in remote
sensing \citep{wald1997fusion}. That protocol assumes that the error does not change across scales. Re-blurring sharp
content of the same video has been used to train or adapt deblurrers
\citep{chen2018reblur2deblur,ren2020fitting,liu2022metatransfer,he2024testtimeblurring,pham2024blur2blur}, and
re-blurring has been turned into a training loss \citep{nah2022reblur}. In learning from noisy data, an exact
degradation kernel turns a more informative measurement into an exact draw at a less informative level, without the
clean image
\citep{moran2020noisier2noise,pang2021r2r,neufeld2024thinning,leiner2025fission,daras2023ambient,daras2024tweedie,krull2024gap,monroy2025gr2r}.
The self-twin applies this construction to blur and noise. Its kernel is estimated without ground truth, it is
applied to a different frame, and the result is used to evaluate rather than to train.

\paragraph{Perception, distortion and hallucination}
\citet{blau2018perception} showed that no restorer can be optimal for both distortion and perceptual quality, so
evaluations along the two axes must disagree. \citet{man2025proxies} built ground-truth-free proxies for both from a
learned prior and found that they pick different winners on real images. In medical imaging, hallucination has been
analysed through the null space of the forward operator \citep{bhadra2021hallucination} and measured with dedicated
indices \citep{tivnan2024hallucination}, and conventional quality metrics have been compared with radiologists'
judgements \citep{kastryulin2023mri}. We confirm the split in a pre-registered test in which fidelity is estimated
from observations rather than from a prior.

\section{Setting: what a re-observation can verify}
\label{sec:setting}

\begin{figure*}[!t]
\centering
\includegraphics[width=\textwidth]{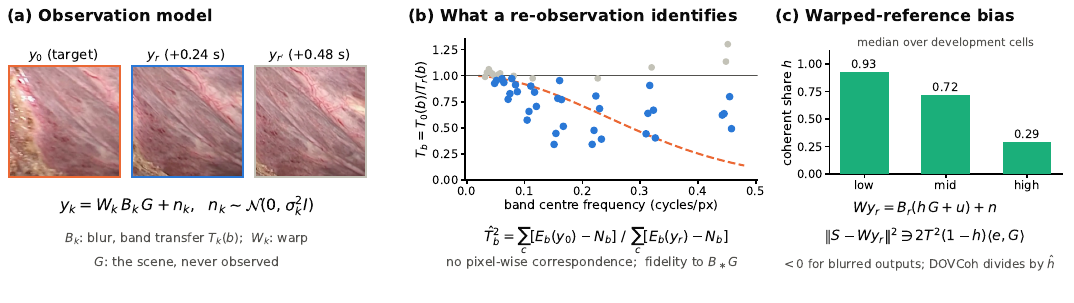}
\caption{What a re-observation can verify, illustrated on the target of Fig.~\ref{fig:question}.
(a) Observation model: every frame sees the same scene through its own warp, blur and noise.
(b) What a re-observation identifies (Proposition~\ref{prop:p3}): the relative transfer $T_b$ of each pyramid band,
estimated on this target from a ratio of band energies summed over registered cells, which needs no pixel-wise
correspondence. Points are bands, six orientations per scale; blue bands are significantly below one and used, grey
bands keep $T_b=1$. The dashed curve is the Gaussian prediction from the two frames' blur estimates.
(c) Why warped references reward blur. Only a share $h$ of the reference content stays coherent after registration
(medians over development cells), which biases the cross term towards blurred outputs. DOVCoh divides the cross term
by $\hat h$. ACE-D, which builds on (b) and (c), is shown step by step in Fig.~\ref{fig:aced}.}
\label{fig:method}
\end{figure*}

We observe one scene $G$ in several frames of a video. In luma,
\begin{equation}
y_k = A_k G + n_k,\qquad A_k = W_k B_k,\qquad n_k\sim\mathcal{N}(0,\sigma_k^2 I),
\label{eq:obs}
\end{equation}
for $k=0,\dots,K$. Frame $k=0$ is the target, the frame to be restored, and frames $k\ge1$ are re-observations:
neighbouring frames that see the same tissue. $B_k$ is a blur and $W_k$ a warp, and the noise is independent across
frames (Fig.~\ref{fig:method}a). A restorer $S$ maps the target to an estimate $S(y_0)$. We assume only that $S$ is weakly differentiable, so it
may be learned and generative. We work in a complex steerable pyramid with cells of 32\,px. On band $b$, blur acts
approximately as a scalar transfer $T_k(b)\in(0,1]$. We write $E_b(\cdot)$ for the energy of band $b$ in a cell and
$P_b$ for the band projection. The quantity of interest is the restorer's error $\|S-G\|^2$, which involves the
unobserved scene.

Propositions~\ref{prop:p1} and~\ref{prop:p2} restate known results on SURE for deblurring
\citep{eldar2009gsure,pesquet2009sure,giryes2011pgsure,ramani2012rps,lucka2018risk} in our notation, because they
explain why estimators built from the target alone fail. Propositions~\ref{prop:p3} and~\ref{prop:p4} are specific to
re-observations.

\begin{proposition}[The target verifies its own range]
\label{prop:p1}
For each band $b$,
\begin{equation}
\widehat{R}_b=\|P_b(S(y_0)-y_0)\|^2-\sigma_0^2\,\mathrm{tr}(P_bP_b^\top)+2\sigma_0^2\,\mathrm{tr}(P_bJ_SP_b^\top)
\end{equation}
is an unbiased estimate of $\mathbb{E}\|P_b(S-B_0G)\|^2$ \citep{stein1981}, where $J_S$ is the Jacobian of the
restorer. Its trace is estimated with one Monte-Carlo probe \citep{ramani2008mcsure}.
\end{proposition}

The estimand of Proposition~\ref{prop:p1} is the \emph{blurred} scene $B_0G$, not $G$, and this has a sharp
consequence. On a band with $T_0(b)<\tfrac12$, an output that removes the band has error $T_0^2E_b(G)$, whereas an
output that restores the band exactly has the larger error $(1-T_0)^2E_b(G)$. The target's own evidence therefore
prefers removing what the blur attenuated to restoring it. Any score that compares the output directly with the
blurred frame inherits this preference. A consistency score that first re-blurs the output, $\|B_0S-y_0\|^2$, does
not, since $B_0G=y_0$ up to noise. It needs the blur $B_0$, however, and it scales errors on band $b$ by $T_0(b)^2$, so
it is nearly blind to errors on the bands that the blur attenuated and cannot verify the detail it removed.
No-reference metrics escape the preference only through an explicit or learned image prior, which rewards plausible
detail whether or not it is in the scene.

\begin{proposition}[Deconvolution is unbiased but ill-conditioned]
\label{prop:p2}
If $T_0(b)$ is known, then $\mathrm{Re}\langle S,G\rangle_b=\mathrm{Re}\langle S,B_0G\rangle_b/T_0(b)$ and
$E_b(G)=E_b(B_0G)/T_0(b)^2$. Hence
\begin{multline}
\widehat{R}^{\,G}_b=E_b(S)-\frac{2}{T_0(b)}\left(\mathrm{Re}\langle S,y_0\rangle_b-\sigma_0^2\,\mathrm{tr}(P_bJ_SP_b^\top)\right)\\
+\frac{1}{T_0(b)^2}\left(E_b(y_0)-\sigma_0^2\,\mathrm{tr}(P_bP_b^\top)\right)
\end{multline}
is an unbiased estimate of $\mathbb{E}\|P_b(S-G)\|^2$. The noise in its cross term is amplified by $1/T_0(b)$, and the
noise in its energy term by $1/T_0(b)^2$.
\end{proposition}

The bands that matter most, those that the blur attenuated, are thus the noisiest to deconvolve. ACE-D therefore
estimates the energy term from the sharper re-observation and deconvolves only the cross term
(Section~\ref{sec:aced}). Re-observations offer
another source of evidence, and the next proposition states what it can identify.

\begin{proposition}[Identifiability under unknown blur]
\label{prop:p3}
Consider frames observed on the same sampling grid, each with an unknown per-band transfer $T_k(b)$ and no parametric
blur model. From second moments, $\mathbb{E}\|P_by_k\|^2-\sigma_k^2\|P_b\|^2=T_k(b)^2E_b(G)$ for every frame $k$. Hence:
\begin{enumerate}
\item[(i)] the transfers are identified only up to a common per-band factor, which is confounded with the scene
spectrum $E_b(G)$;
\item[(ii)] the relative transfers $T_0(b)/T_k(b)$ are identified from ratios of band energies summed over the field of
view, without pixel-wise correspondence;
\item[(iii)] the identifiable estimand, per band, is fidelity to $G_*=B_*G$ with $B_*(b)=\max_kT_k(b)$, on the bands
where the observations together carry signal above their noise.
\end{enumerate}
Detail beyond $B_*$ is not identifiable without additional assumptions.
\end{proposition}

Three remarks delimit this statement.
\begin{enumerate}
\item \emph{Scope.} The proposition does not contradict multi-frame super-resolution or multi-frame deconvolution,
which recover detail beyond every single frame. Those methods assume either a known or parametric blur, or aliasing
across sub-pixel shifts of undersampled frames. Under our observation model, which allows an unknown blur per frame,
such assumptions are exactly the additional information that resolves the common factor in (i), and their
reconstructions can then be ranked against re-observations but not audited by them.
\item \emph{Composite reference.} $B_*$ is a per-band maximum, so different bands may be best observed in different
frames, and it need not correspond to any single frame. The estimand is therefore defined at three levels:
  \begin{itemize}
  \item the identifiable target $B_*G$;
  \item the target supported by the reference that an estimator actually uses (one registered sharper frame for
  ACE-D);
  \item the part of that target that remains auditable after noise and registration.
  \end{itemize}
Our estimators operate at the second level and report the third as their evidence coverage
(Section~\ref{sec:aced}).
\item \emph{Noise.} Averaging several observations raises the signal-to-noise ratio of a band. A band can therefore be
observable jointly even if it is not observable in any single frame. This is why statement (iii) refers to the
observations together.
\end{enumerate}

Band energies summed over many cells are unchanged by translation and, to first order, by small smooth deformations.
Rotation, scaling and illumination changes do alter oriented band energies. Section~\ref{sec:res-k} quantifies how
much this matters in practice.

Phase does not offer another route. Above about 0.2\,cycles/px, re-observations are nearly incoherent with the target:
on clean development frames registered with optical flow, the median coherence is 0.04--0.36 at 0.45--0.23\,cycles/px.
This loss reflects genuine frame-to-frame change rather than a registration error that better alignment could remove.
A learned perceptual metric can still rank detail beyond every observation correctly on average, but its ranking
cannot be audited. Learning from noisy data meets the same limit, since no operation on one measurement yields a
cleaner one. A self-consistent generative process can go beyond the limit by identifying the clean
\emph{distribution} \citep{daras2023consistent,daras2024tweedie}. It then samples the posterior of a frame rather than
recovering that frame's detail, so it cannot verify that detail.

The last proposition underlies an exploratory extension (Section~\ref{sec:res-twin}). It avoids deconvolution by
degrading the sharper frame instead of deblurring the target.

\begin{proposition}[The self-twin; exploratory extension]
\label{prop:p4}
Let $r$ be a sharper re-observation and $K(b)=T_0(b)/T_r(b)\le1$. Whenever $\sigma_rK\le\sigma_0$, form the twin
\begin{equation}
\tilde D=Ky_r+\tilde n,\qquad \tilde n\sim\mathcal N\!\left(0,\;\sigma_0^2I-\sigma_r^2KK^\top\right).
\label{eq:twin}
\end{equation}
Then $\tilde D=T_0G_r+(Kn_r+\tilde n)$ with $Kn_r+\tilde n\sim\mathcal N(0,\sigma_0^2I)$: the twin is an exact draw
from the target's observation model, applied to the scene content $G_r$ of frame $r$, and its ground truth $B_rG_r$ is
aligned with it by construction. If, in addition, the restorer's risk is stationary between neighbouring frames, then
$\mathbb E\|S(\tilde D)-B_rG_r\|^2=\mathbb E\|S(y_0)-B_rG_0\|^2$. This is fidelity to the sharper observation, the
estimand of Proposition~\ref{prop:p3} on the bands where $K<1$. Per band, it is estimated without bias by
\begin{equation}
\|P_b(S(\tilde D)-y_r)\|^2-\sigma_r^2\,\mathrm{tr}(P_bP_b^\top)+2\sigma_r^2\,\mathrm{tr}(P_bJ_SKP_b^\top).
\end{equation}
\end{proposition}

The twin needs no deconvolution, so its variance is $O(\sigma_r^2)$ rather than $O(\sigma_0^2/T_0^2)$. It needs no
registration either, because the twin and its truth share the geometry of frame $r$. In exchange, it assumes that the
restorer behaves alike on neighbouring frames. This assumption fails under scene change and under behaviour that
depends on the exact content, such as hallucination tied to a particular texture, and we test it under misspecified
blur and under compression (Section~\ref{sec:res-twin}). A unit test on one development frame, with four linear
restorers and six noise draws, gave a bias of at most 0.002 against twin errors of 0.42--0.84. The construction is an
instance of the exact degradation kernels used in learning from noisy data
\citep{moran2020noisier2noise,pang2021r2r,neufeld2024thinning,krull2024gap}. Here it is applied to blur, with a kernel
estimated without ground truth from a different frame, and it is used to evaluate rather than to train.

\section{Estimators}
\label{sec:estimators}

\begin{figure*}[p]
\centering
\includegraphics[width=0.86\textwidth]{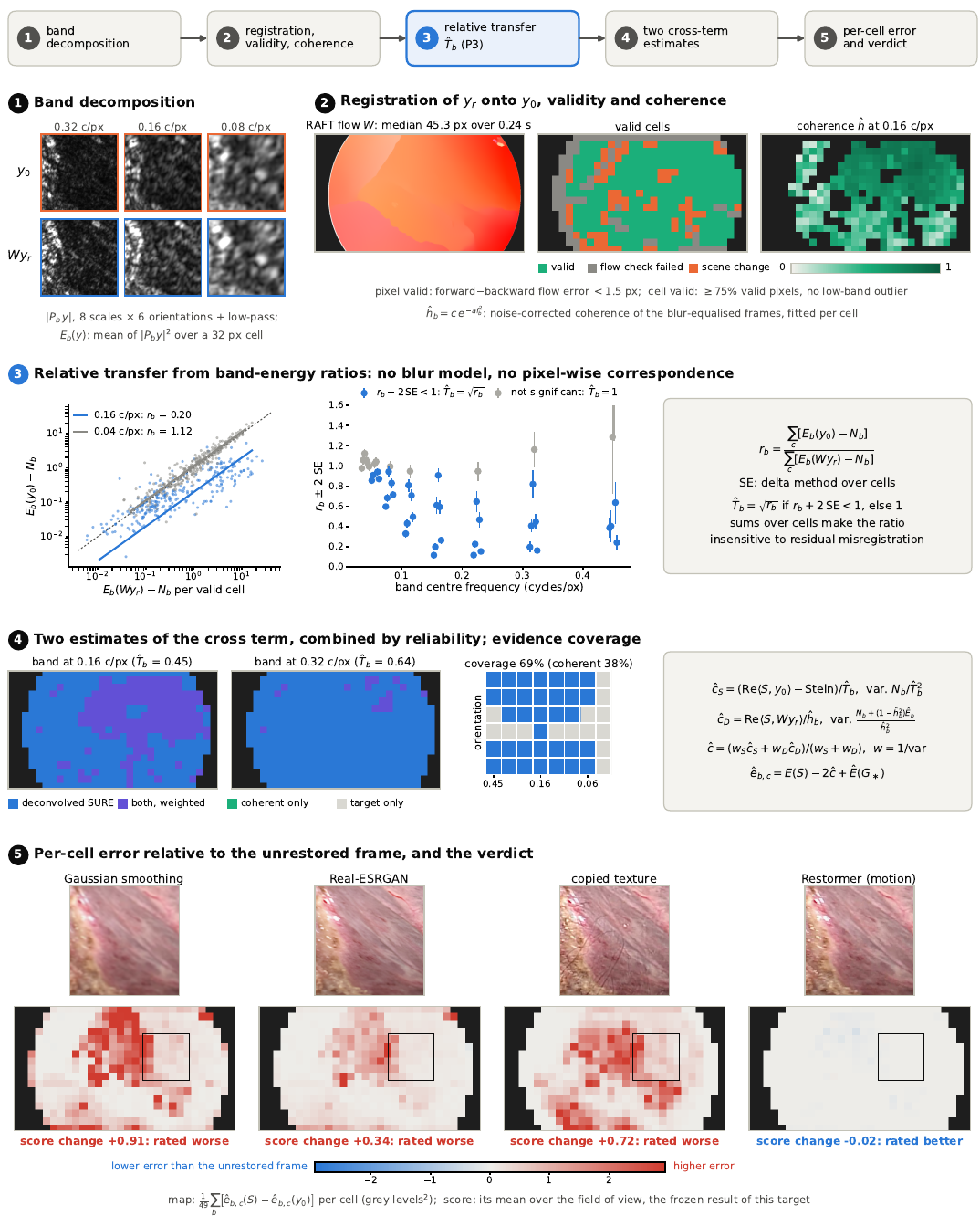}
\caption{ACE-D step by step, on the real target of Figs.~\ref{fig:question} and~\ref{fig:method}.
(1)~The target $y_0$ and the re-observation $y_r$, registered onto it, are decomposed into 48 oriented bands and a
low-pass residual; band magnitudes are shown at three scales on the zoom of Fig.~\ref{fig:question}.
(2)~RAFT registers $y_r$ onto $y_0$ on the degraded frames, never on a restorer's output. A cell is used if its flow
is consistent and its low-band discrepancy is not an outlier, and the coherent share $\hat h$ is estimated without
ground truth.
(3)~The relative transfer of each band is the ratio of noise-corrected band energies summed over valid cells (left:
two bands, one point per cell). It is used only where it is significantly below one (middle: ratio $\pm2$ SE per
band). This step accounts for nearly all of ACE-D's improvement over the target's own SURE
(Section~\ref{sec:res-j}).
(4)~Per band and cell, the cross term with the scene is estimated from the target's SURE deconvolved by $\hat T_b$ and,
where the registered re-observation is coherent, from the re-observation; the two are combined by inverse variance
(maps: the evidence used on two bands; grid: the bands that draw on the re-observation, which define the evidence
coverage of Section~\ref{sec:aced}).
(5)~The resulting per-cell error relative to the unrestored frame for four outputs. Smoothing, Real-ESRGAN and the
copied texture are rated worse, most strongly on textured tissue, and Restormer is rated nearly unchanged; the score
changes are the frozen results of this target. The estimand is the scene as sharp as $y_r$ on the bands where
$\hat T_b<1$, not the scene itself.}
\label{fig:aced}
\end{figure*}

All estimators operate on luma in a complex steerable pyramid \citep{portilla2000texture} with 8 scales and 6
orientations plus a low-pass residual (49 entries per cell), over cells of 32\,px. A restorer is scored by the mean of
its estimated error over the cells inside the field of view (FOV). The noise variance is estimated from the data as
the median Immerk{\ae}r estimate \citep{immerkaer1996noise} over every 15th frame of a clip. No estimator uses the ground truth, and none of the proposed estimators uses
the restorer's output for registration. Fig.~\ref{fig:aced} shows each step of ACE-D on a real target.

\subsection{Baselines}
\label{sec:baselines}
The output-aligned protocol (OA) warps the nearest cleaner earlier frame towards each restorer's output with optical
flow (RAFT; \citealp{teed2020raft}), as SurgClean does for desmoking, defogging and desplashing
\citep{pei2026surgclean}. We restrict scoring
to a forward--backward flow-consistency mask (error below 1.5\,px) within the FOV, and compute MSE, SSIM, CW-SSIM and
LPIPS. The mask is our addition: SurgClean describes its flow mask only for its training loss. The NA
protocol (no dense alignment) uses the same scores against the nearest cleaner frame, aligned only by a global
homography. We write
OA-MSE, OA-LPIPS, NA-MSE and NA-LPIPS for the combinations of protocol and score; OA-MSE is the warped-reference MSE
used in surgical papers, and OA-LPIPS is its perceptual counterpart. As no-reference
baselines we use NIQE, BRISQUE, MUSIQ and CLIP-IQA+.

\subsection{Coherence-corrected re-observation (DOV, DOVCoh)}
The reference is the nearest markedly sharper later frame. It is registered to the target by RAFT, computed on the
degraded frames and never on the output. A pixel is valid if its forward--backward error is below 1.5\,px. A cell is
valid if at least 75\% of its pixels are valid and its low-band, blur-equalised discrepancy is not an outlier, which
guards against scene change. DOV compares the output, blurred to the reference's level, with the warped reference in
each band. DOVCoh corrects the cross term for the coherent share,
\begin{equation}
\hat e_b=\frac{E_b(B_rS)-2\,\mathrm{Re}\langle B_rS,\,Wy_r\rangle_b/\hat h_b+E_b(Wy_r)-N_b}{T_r(b)^2},
\end{equation}
where $\hat h_b$ is a ground-truth-free, noise-corrected coherence between the blur-equalised target and reference,
fitted per cell as $c\exp(-af^2)$ over the scales with a signal-to-noise ratio of at least one. Only entries with
$\hat h_b\ge0.5$, which we call auditable, are scored.

\subsection{SURE against the target (ACE-S1)}
Per entry, ACE-S1 estimates
\begin{equation}
\hat e=E(S)-2\left(\mathrm{Re}\langle S,y_0\rangle-\mathrm{Stein}\right)+\left(E(y_0)-N\right),
\end{equation}
where the Stein term is estimated with one Monte-Carlo probe: the restorer is re-run on $y_0+\delta\varepsilon$, with
$\delta=0.5$ and $\varepsilon$ independent across channels at the estimated noise variance. Its estimand is the
blurred scene (Proposition~\ref{prop:p1}).

\subsection{ACE-D}
\label{sec:aced}
ACE-D first estimates the relative transfer of each band. Let $r_b$ be the ratio of the summed noise-corrected band
energies of the target and of the registered sharper reference over valid cells. We set $T_b=\sqrt{r_b}$ if
$r_b+2\,\mathrm{SE}<1$, with SE a delta-method standard error over cells, and $T_b=1$ otherwise. The low-pass residual
keeps $T=1$, and no blur model or blur estimate is used (Proposition~\ref{prop:p3}).

On bands with $T_b<1$, the cross term $\mathrm{Re}\langle S,G_*\rangle$ is then estimated in two ways and combined by
inverse variance. The deconvolved SURE term $(\mathrm{Re}\langle S,y_0\rangle-\mathrm{Stein})/T_b$ has a variance
proportional to $N/T_b^2$ and is used where the target carries significant signal (noise-corrected energy over cells
with $z\ge2$; Proposition~\ref{prop:p2}). The coherent re-observation term $\mathrm{Re}\langle S,y_\mathrm{ref}\rangle/h$
has variance $(N+(1-h^2)E(G_*))/h^2$ and is used on registered cells with $h\ge0.5$. The error estimate is
$\hat e=E(S)-2\hat c+\hat E(G_*)$, where $\hat c$ is the combined cross term, $\hat E(G_*)=E(y_\mathrm{ref})-N$ on bands
with $T_b<1$, and $\hat E(G_*)=E(y_0)-N$ elsewhere. Entries with neither kind of evidence fall back to ACE-S1, so that
no entry is excluded. Per band, the estimand is therefore the scene as sharp as the reference where $T_b<1$, and the
target's blurred scene elsewhere. All parameters ($\delta=0.5$, $h\ge0.5$, $z=2$ and 32\,px cells) were fixed before the
confirmatory tests.

\paragraph{Evidence coverage}
A fidelity score alone does not say how much of the image it rests on. ACE-D therefore reports two coverages with
each score (Fig.~\ref{fig:aced}, step 4). The first is the share of field-of-view cell--band entries, over all bands, on
which the estimate draws on the re-observation: entries on attenuated bands ($T_b<1$) whose cross term uses the
relative transfer or the coherent term. On the other entries the target alone is evidence. Almost all of them lie on
bands on which the re-observation is not detectably sharper ($T_b=1$), where fidelity is verified only up to the
target's own sharpness; entries that fall back to ACE-S1 on attenuated bands are rare. The second coverage is the share
of entries on which the coherence-corrected term is available. Because the deconvolved term is decided per band, the
first coverage varies mainly across bands, and the second carries the spatial pattern: registered, coherent tissue.
Coverage depends on the target and its re-observations, not on the restorer. It therefore qualifies verdicts on
different targets rather than differences between restorers on one target: a verdict on a target with low coverage
rests largely on the target's own evidence. It states how much of a verdict the re-observation supports, not how
confident the verdict is (Section~\ref{sec:res-real}), and on real video it is far from complete.

\subsection{From theory to practice: exact properties and approximations}
\label{sec:approx}
Some properties of ACE-D are exact under the observation model, and others hold only approximately.
Proposition~\ref{prop:p1} is exact for Gaussian white noise of known variance; with a known transfer, the deconvolved
cross term of Proposition~\ref{prop:p2} is unbiased; and a Monte-Carlo trace estimate of the divergence is unbiased
when it uses an exact Jacobian-vector product. Our probe is a finite difference with $\delta=0.5$, which is exact for
linear restorers and otherwise adds a finite-difference bias besides variance. In practice, however, the noise variance, the relative transfer and the coherence are estimated, so ACE-D is
a plug-in estimator whose bias follows the errors of these estimates. We measure the error of the relative transfer
directly (Section~\ref{sec:res-k}), and Section~\ref{sec:res-codec} shows where the noise estimate fails. The
coherence correction further assumes that the incoherent part $u$ of the registered reference is uncorrelated with the
scene and with the restorer's output; a restorer that reproduced structure correlated with $u$, for example by copying
content from neighbouring frames, would bias the corrected term. Finally, the two cross-term estimates share the
target and the estimated transfer, so they are not independent. The inverse-variance weights ignore this correlation
and are reliability weights rather than the minimum-variance combination; the ablation in Section~\ref{sec:res-j}
compares them with equal weights.

Because of these approximations, we validate ACE-D empirically as an instrument for ranking restorers, by the accuracy
with which it orders outputs as the ground truth does. We do not claim calibrated absolute errors: an earlier
calibration criterion failed (Section~\ref{sec:res-bias}).

\subsection{Exploratory extension: self-twin estimators (ACE-T, ACE-Tfull)}
\label{sec:acet}
The twin is formed from the first sharper re-observation $y_r$, unregistered, with $K=T_b$ taken from ACE-D. The
added noise $\tilde n$ is white noise at the target's level, band-filtered with gains $\sqrt{1-T_b^2}$, so that the
twin's noise is white at the target's level as in Eq.~(\ref{eq:twin}); the low-pass residual is not degraded. Each
restorer is run on $\tilde D$ and on a probe $\tilde D+\delta K\varepsilon$, and per entry the twin error is
\begin{equation}
\hat e_\mathrm{tw}=E(\tilde S)-2\left(\mathrm{Re}\langle\tilde S,y_r\rangle-\mathrm{Stein}_K\right)+\left(E(y_r)-N\right),
\end{equation}
with $\tilde S=S(\tilde D)$. ACE-T uses $\hat e_\mathrm{tw}$ on the bands that the target lost ($T_b<1$) and ACE-S1 on
the bands that it kept ($T_b=1$), which the target verifies itself. ACE-Tfull uses $\hat e_\mathrm{tw}$ on every band.
Under compression, the twin is built from the compressed reference and is not re-encoded; the consequences of this
mismatch with the target's observation model are examined in Section~\ref{sec:res-codec}.

Each restorer is run four times per target: on the target, on its probe, on the twin and on the twin's probe. On a
single RTX~5070 GPU, the complete protocol, covering seven restorers, the identity, four known-answer outputs and all estimators, took a
median of 16\,s per target (interquartile range 13--23\,s).

\section{Validation design}
\label{sec:validation}

\paragraph{Pre-registration}
Every design was fixed in a dated, version-controlled design log before its test clips were selected and degraded, and
before any test result was viewed. The videos themselves are public; what did not exist when a design was fixed is the
test material derived from them. Development and test sources were designated in advance. Each method had at most
three development rounds and a kill rule. Each confirmatory test was run once, crash fixes were logged, and failed
criteria are reported as failed. Hypotheses generated from the outputs of one test were tested only on clips that had
not been drawn when they were written. Analyses added after a test are labelled exploratory; those that required new
runs, an H.264 bit-rate sweep and two tests of the relative transfer, were fixed in the log before they were run. The
\hyperref[sec:supp]{Supplementary Material} lists the commit
at which each stage was frozen, shows every confirmatory criterion with its estimate, interval and outcome, and
documents the two incidents that occurred during the final test.

\paragraph{Data}
We use two surgical domains. For laparoscopic cholecystectomy we use HeiChole \citep{wagner2023heichole}, with
16 development and 17 test videos designated by video (eight of the development videos were the test videos of the
first re-observation test and served only for development afterwards), and Cholec80 \citep{twinanda2017endonet}, of which video01--05 serve
for development and video09--80 for testing. For endoscopic endonasal pituitary surgery we use PitVis
\citep{das2025pitvis}, with video\_01--03 for development and video\_04--25 for testing; it is a second domain with a
moving image circle. Frames are analysed over the full field of view and at native resolution, except that 1080-line
video is area-downsampled by a factor of two and anamorphic PAL video is resampled to square pixels, so that a pixel
of blur has a comparable meaning across datasets; 50-fps streams are decimated to 25\,fps. Synthetic ground truth comes from 150-frame clips (6\,s at 25\,fps) selected for sharpness and
brightness and then degraded, so that the clean clip is the ground truth. The first re-observation test used 16 clips
with 35 targets, and its re-test 24 new clips with 45 targets. The consensus-pair test used 72 Cholec80 videos with 91--127 targets per condition. The fidelity and
self-twin tests used 88 laparoscopic videos (17 HeiChole and 71 Cholec80) with one new clip each and 113--152 targets
per condition, together with 21 PitVis videos with 11--38 targets per condition; one designated Cholec80 video and
one PitVis video yielded no usable clip (\hyperref[sec:supp]{Supplementary Material}). Every test clip lies at least ten
clip lengths away from any clip used earlier. The real-data audit uses 398 targets from 105 videos without synthetic
degradation.

\paragraph{Degradations}
The added Gaussian blur width varies over time: its logarithm follows an AR(1) process with standard deviation 0.55
and an autocorrelation of 0.96 per frame. Additive noise has a standard deviation of 2 grey levels. We use median
widths of 0.15, 0.3, 0.6 and 1.4\,px. The blur measured on real targets (quartiles 0.40, 0.50 and 0.64\,px) lies mostly
between the 0.3 and 0.6\,px levels, which therefore cover the typical severity of real video. Misspecified blur is simulated with
motion blur and with spatially varying blur at 0.6\,px, and compression with JPEG at quality 90 at 0.3 and 1.4\,px. A
target is a frame among frames 10--49 of a clip that lies among the clip's 25\% most degraded frames and has at least
four markedly sharper frames, by estimated blur, among the next 100; these are its re-observations.

\paragraph{Restorers and known answers}
None of the restorers was tuned on evaluation data. Besides the identity (the unrestored frame), they comprise Wiener
deconvolution at the estimated blur and at half and 1.5 times that blur, unsharp masking, Restormer for motion and for
defocus deblurring \citep{zamir2022restormer}, and Real-ESRGAN \citep{wang2021realesrgan}. Four known-answer outputs
are compared against the identity: Gaussian smoothing, a hallucinator that copies texture from an unrelated video at
matched band energy, and two phase scramblers that keep each band's local energy but randomise its phase at
0.08--0.16 and 0.23--0.45\,cycles/px. In simulation these are \emph{known answers}: the ground truth confirms that
they are worse than the input, by the consensus rule below. On real video there is no ground truth, so the same
outputs serve only as \emph{deliberately degraded controls}. They are expected to be worse, which is not proven for
every frame. For instance, smoothing could in principle lower the error of a very noisy frame. The pair endpoints
below rank ten outputs: the seven restorers, the identity, Gaussian smoothing and the copied texture. The two phase
scramblers enter only the known-answer checks.

\paragraph{Ground-truth criteria and endpoints}
We use four image ground truths, namely the full-field MSE, $1-$SSIM, LPIPS and a per-band error, and a descriptive task
truth, the change of a binary instrument segmentation. The image truths often disagree, with a pooled Kendall $\tau$
of 0.24--0.78. The endpoints are therefore defined so as not to choose between them. A \emph{consensus pair} (H1) is a
pair of outputs that all four image truths order alike, each by at least 5\%. \emph{Known answers} (H2b) apply the
same rule against the identity. \emph{Fidelity pairs} (J1) are those whose MSE truth differs by at least 5\%, and
\emph{disagreement pairs} (J2) are those on which the MSE and LPIPS truths disagree in sign, each by at least 5\%.

\paragraph{Statistics}
The consensus-pair, fidelity and self-twin tests use one clip per video, and their confirmatory criteria use 99\%
confidence intervals from a cluster bootstrap over videos with 2000 resamples. The two earlier re-observation tests,
with two or three clips per video, decided on point estimates and report 95\% intervals from a bootstrap over clips.
Exploratory analyses use 500--2000 resamples, as stated with each table of the \hyperref[sec:supp]{Supplementary Material}. The descriptive real-data audit reports 95\% intervals from a
bootstrap over videos, and exact one-sided bounds for outcomes with no observed events.

\section{Results}
\label{sec:results}

\subsection{Warped-reference evaluation is biased towards blur}
\label{sec:res-bias}

The first re-observation estimator failed its confirmatory test. On synthetic blur, DOV ranked restorers with
Kendall $\tau=0.43$ (95\% CI 0.24--0.71) against the ground-truth ranking, below the pre-registered threshold of 0.8.
The warped-reference protocols were close to random (OA 0.14, NA 0.14, no-reference $-0.05$). The pattern of DOV's
errors pointed to the cause: its estimate minus the truth was $-0.6$ for smoothing, $-0.4$ for the identity and $+0.4$
for over-sharpened Wiener deconvolution.

A warped re-observation of the scene can be written $Wy_r=B_r(hG+u)+n$. Here $h<1$ is the coherent share of the
content, the part that survives registration jitter and frame-to-frame change, and $u$ is the incoherent remainder.
The plain discrepancy between an output and such a reference then contains the term $2T^2(1-h)\langle e,G\rangle$. This
term is negative for under-restoring outputs and positive for over-sharpened ones, so it favours outputs that are as
blurred as the reference. The same term acts on references warped onto the output, which is why the SurgClean-style
protocol ranks smoothing best. On development data, the true $h$ on auditable cells had medians of 0.93, 0.72 and 0.29 in
the low, middle and high bands (Fig.~\ref{fig:method}c). This loss is genuine frame-to-frame change and cannot be
removed by better registration.

DOVCoh, which divides the cross term by a ground-truth-free estimate of $h$, then passed its confirmatory test on 24
new clips with 45 targets. It ranked restorers with $\tau=1.00$ (95\% CI 0.81--1.00), against 0.43 for OA, 0.14 for NA and
$-0.14$ for the no-reference protocol. It detected the copied-texture hallucination in 0.92 and 0.88 of targets in the
middle and high bands, and rejected injected scene changes in 0.93. Its absolute error calibration failed in every
run and is not claimed. When learned restorers were added and the blur was misspecified (motion blur, spatially
varying blur, and reference-blur estimates biased by a factor of 0.8 or 1.25), DOVCoh kept $\tau$ between 0.82 and
1.00, whereas OA reached at most 0.47.

\subsection{Ground-truth-free estimation of pixel fidelity}
\label{sec:res-j}

\begin{figure*}[!t]
\centering
\includegraphics[width=\textwidth]{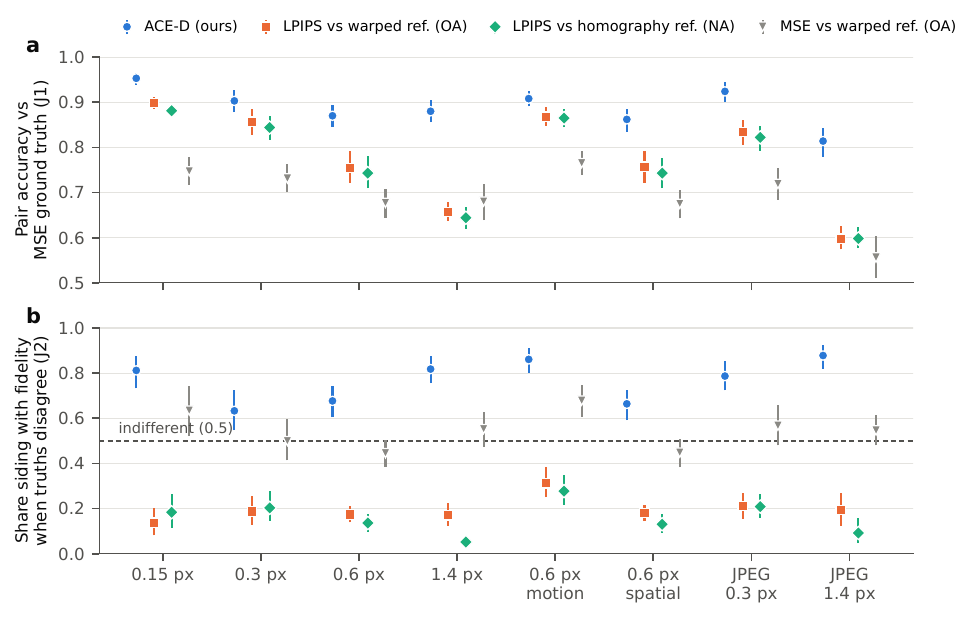}
\caption{Ground-truth-free estimation of pixel fidelity on the laparoscopic test set (88 videos). (a) Pair accuracy
against the full-field MSE ground truth (J1), over pairs of the ten outputs whose truth differs by at least 5\%.
(b) Share of the pairs on which the MSE and LPIPS ground truths disagree (each by at least 5\%) that each protocol
orders as the MSE truth does (J2); 0.5 means indifference between the two criteria. Points are estimates and bars are
99\% cluster-bootstrap confidence intervals over videos (2000 resamples). Confirmatory criteria were evaluated at 0.3
and 0.6\,px; the other conditions are descriptive.}
\label{fig:j}
\end{figure*}

\begin{table}[!t]
\centering
\caption{Confirmatory fidelity criteria on 88 laparoscopic test videos (99\% CIs; cluster bootstrap over videos).}
\label{tab:j}
\scriptsize
\setlength{\tabcolsep}{3pt}
\begin{tabular}{lcc}
\toprule
 & 0.3\,px & 0.6\,px\\
\midrule
J1: ACE-D $-$ OA-LPIPS & $+0.046$ [0.025, 0.066] & $+0.116$ [0.080, 0.153]\\
J1: ACE-D $-$ NA-LPIPS & $+0.059$ [0.036, 0.081] & $+0.127$ [0.091, 0.162]\\
J1: ACE-D $-$ OA-MSE & $+0.172$ [0.144, 0.199] & $+0.193$ [0.166, 0.224]\\
J2: ACE-D & 0.63 [0.55, 0.73] & 0.68 [0.61, 0.74]\\
J2: OA-LPIPS & 0.19 [0.13, 0.26] & 0.17 [0.14, 0.21]\\
J2: NA-LPIPS & 0.20 [0.15, 0.28] & 0.14 [0.10, 0.18]\\
J3: ACE-D $-$ OA-LPIPS & $-0.006$ [$-0.018$, 0.004] & --\\
J4: known answers & \multicolumn{2}{c}{1.000 in all 32 cells}\\
\bottomrule
\end{tabular}
\end{table}

The fidelity test was pre-registered after the consensus-pair test (Section~\ref{sec:res-h}), whose results
motivated it, and run once on new data: 88 laparoscopic videos
with one new clip each. All five confirmatory criteria passed (Table~\ref{tab:j}, Fig.~\ref{fig:j}). Without ground
truth, ACE-D ordered restorers by pixel fidelity more accurately than the LPIPS protocols and the warped-MSE protocol
used in surgical papers, by 4.6 and 17.2 percentage points at 0.3\,px and by 11.6 and 19.3 points at 0.6\,px. Where the
fidelity and perception truths disagreed, the protocols split: ACE-D sided with fidelity in about two thirds of pairs,
and the LPIPS protocols sided with perception in about four fifths or more. On the pairs where all truths agree, ACE-D was
not worse than OA-LPIPS at 0.3\,px, although the margin was small (lower bound $-0.018$ against a limit of $-0.02$), and
its known answers were correct in all 32 cells.

Beyond the confirmatory criteria, the advantage of ACE-D on J1 was positive in all eight conditions, from $+0.040$
under motion misspecification to $+0.223$ at 1.4\,px, and the J2 split held in every condition (ACE-D 0.63--0.88,
OA-LPIPS 0.14--0.31). Against the per-band error truth, ACE-D and OA-LPIPS were level at 0.15 and 0.3\,px and under
motion, and ACE-D led in the other five conditions. DOVCoh also tracked fidelity on this test (J1 of 0.79--0.86), but
below ACE-D in every condition. When used to select a restorer, ACE-D's pick had a lower capped excess error than
OA-LPIPS's at 0.6 and 1.4\,px, under spatially varying blur and in both JPEG conditions, and a slightly higher one under
motion misspecification. One limitation is that on consensus pairs ACE-D fell below OA-LPIPS under motion
misspecification ($-0.039$, $-0.059$ to $-0.022$) and at JPEG 1.4\,px ($-0.081$, $-0.136$ to $-0.027$);
Section~\ref{sec:res-codec} traces the second of these losses. The instrument-segmentation truth sided with neither
criterion: on disagreement pairs, it agreed with the MSE truth in 0.42--0.51 of pairs in seven conditions and in 0.64
under motion misspecification. On the 21 PitVis videos, ACE-D beat warped MSE in all eight conditions and OA-LPIPS in
five, was level in the other three, and reproduced the J2 split and the known answers. Per-condition results for both
domains are given in the \hyperref[sec:supp]{Supplementary Material}.

Two further analyses address whether this advantage depends on the deliberately degraded outputs or on a single
component; both are exploratory analyses of the same test runs. Restricted to the seven practical restorers and the
unrestored frame, ACE-D still ordered outputs by pixel fidelity more accurately than OA-LPIPS, by 4.9 points at 0.3\,px
(99\% CI 2.6--7.8) and 14.8 points at 0.6\,px (10.1--18.9), and than warped MSE by 12.2 and 16.0 points. Its advantage
over OA-LPIPS had a 99\% interval above zero in all eight conditions, with estimates from 3.0 points at 0.15\,px to
21.9 points at 1.4\,px. Selecting a single restorer is a harder task than ordering pairs. ACE-D's pick was within 10\%
of the best achievable error more often than OA-LPIPS's in six of the eight conditions, for example in 49\% against
29\% of targets at 0.6\,px, but less often at 0.15\,px (50\% against 59\%) and under motion misspecification (49\%
against 71\%).

\begin{table}[!t]
\centering
\caption{Ablation of ACE-D on the laparoscopic test runs (exploratory). J1: fidelity-pair accuracy; H1: consensus-pair
accuracy. Target SURE: the target's own evidence only; $+$deconvolution: its cross term divided by the estimated
relative transfer; $+$coherent term: the coherence-corrected re-observation term only; both terms combined with equal
or inverse-variance (ACE-D) weights. Bold: highest accuracy in each column (ties in bold).}
\label{tab:ablation}
\scriptsize
\setlength{\tabcolsep}{3pt}
\begin{tabular}{lcccccc}
\toprule
 & \multicolumn{3}{c}{J1} & \multicolumn{3}{c}{H1}\\
\cmidrule(lr){2-4}\cmidrule(lr){5-7}
 & 0.3\,px & 0.6\,px & 1.4\,px & 0.3\,px & 0.6\,px & 1.4\,px\\
\midrule
Target SURE only & 0.820 & 0.652 & 0.574 & 0.917 & 0.789 & 0.639\\
$+$deconvolution & 0.897 & 0.868 & 0.878 & 0.970 & 0.959 & 0.912\\
$+$coherent term only & 0.842 & 0.698 & 0.628 & 0.938 & 0.837 & 0.700\\
both, equal weights & \textbf{0.903} & \textbf{0.872} & \textbf{0.882} & \textbf{0.972} & \textbf{0.961} &
\textbf{0.916}\\
both, inverse variance (ACE-D) & \textbf{0.903} & 0.870 & 0.880 & 0.971 & 0.960 & 0.914\\
\bottomrule
\end{tabular}
\end{table}

The ablation (Table~\ref{tab:ablation}) locates the gain. Deconvolving the target's own SURE with the relative transfer
estimated from the re-observation accounts for nearly all of the improvement over the target's own SURE: at 0.6\,px, fidelity-pair accuracy rises from 0.652 for
the target alone to 0.868. The coherence-corrected cross term alone helps less (0.698), and adding it to the
deconvolved term with ACE-D's weights adds at most 0.6 points in any of the eight conditions. The weighting matters little: equal and
inverse-variance weights differ by at most 0.8 points in fidelity-pair and 1.0 point in consensus-pair accuracy, and
the largest difference, at JPEG 1.4\,px, favours equal weights. Equal weights were marginally ahead in 10 of the 16
comparisons; we keep the inverse-variance weights that were frozen before the test, since a post hoc switch would gain
at most one point. The full ablation is given in the \hyperref[sec:supp]{Supplementary Material}. The re-observation therefore matters mainly through
the relative transfer it provides, which is what Proposition~\ref{prop:p3} identifies. Section~\ref{sec:res-k} tests
how accurately it is estimated.

The baselines differ from ACE-D not only in the score but also in the reference frame, its registration and the cells
scored. A same-reference control separates these factors: MSE against the registered re-observation that ACE-D uses,
on the same valid cells, without blur equalisation or coherence correction. Its fidelity-pair accuracy was 0.64--0.79
across the eight conditions, 1--9 points above warped MSE, and ACE-D exceeded it by 12--19 points, with 99\% intervals
of the difference above 0.09 in every condition, and above 0.03 among practical restorers alone. The choice of
reference and registration thus explains a small part of the gap to warped MSE, and the estimator the rest.

\subsection{Accuracy of the relative transfer}
\label{sec:res-k}

Proposition~\ref{prop:p3} needs band energies only, not pixel-wise correspondence, so the relative transfer should
tolerate misregistration. In an exploratory test fixed in the design log before it was run, we took one sharp frame
from each of ten development videos, blurred it by 0.9\,px as the target and by 0.35\,px as the reference, added noise
to both, and transformed the reference by a known shift, rotation, scaling, smooth non-rigid deformation or brightness
gain. The estimate came from the frozen pipeline, including RAFT registration and the validity masks, and was
compared with the true transfer on the bands that the blur attenuated, whose true transfers ranged from 0.15 to 0.95.
The median absolute error was 0.001--0.002 without a transform and after whole-pixel shifts of 1 and 2\,px,
0.016--0.021 after rotations of up to 10$^\circ$, scalings of up to 10\% and deformations of up to 4\,px, and 0.033
after a half-pixel shift. The error had the same sign under every transform that requires resampling, the half-pixel
shift included, which points to interpolation rather than to the geometry of the motion. Large transforms reduced the
share of valid cells, from 97\% to 73\% after a 10$^\circ$ rotation and to 61\% after a 10\% enlargement, but not the
accuracy on the cells that remained. A change of brightness, in contrast, biased the estimate in the direction stated
before the run, by $+0.075$ for a gain of 0.9 and $-0.047$ for a gain of 1.1, because no exposure normalisation is
applied. Such changes are common in endoscopy, where the light source moves with the camera. On the real audit
targets, the exposure gain of the reference relative to the target, estimated from the energy of the low-pass
residual over registered cells, lay between 0.84 and 1.39 for 80\% of laparoscopic targets and differed from one by
more than 10\% on 42\% of them; in the simulated test runs, which use real frame sequences, the range was narrower
(0.93--1.09). In a further exploratory test, fixed in the design log before it was run, dividing the reference's band
energies by the squared gain $g^2$ (and, in the estimator, its cross term by $g$) removed the brightness error (0.002 for a gain of 0.9 and 0.016 for 1.1) and left every
geometric error unchanged. It did not change what ACE-D concluded, however. On the real audit, the normalised variant
rated neither control better on any target and gave the same sign to every Real-ESRGAN verdict, and on the
laparoscopic test runs its fidelity- and consensus-pair accuracies were within one point of ACE-D's in all eight
conditions, with every 99\% interval of the difference including zero. A gain rescales the cross term of every output
alike, and in these data it changed the order of few outputs. We therefore keep the frozen estimator and recommend the
normalisation as a cheap safeguard for absolute scores.

\subsection{Severity, standard baselines and disagreement between ground truths}
\label{sec:res-severity}

\begin{table*}[!t]
\centering
\caption{Consensus-pair accuracy (H1) in the pre-registered consensus-pair test on 72 Cholec80 videos. A pair of
outputs counts when all four ground-truth criteria order it alike, each by at least 5\%. Bold: highest accuracy among
the ground-truth-free estimators in each column. The oracle, below the rule, computes ACE-D's estimand from the ground
truth and is not ranked.}
\label{tab:h}
\small
\begin{tabular}{lcccccc}
\toprule
 & 0.15\,px & 0.3\,px & 0.6\,px & 1.4\,px & JPEG, 0.3\,px & JPEG, 1.4\,px\\
\midrule
ACE-D & \textbf{0.988} & \textbf{0.980} & 0.960 & 0.897 & \textbf{0.974} & 0.726\\
ACE-S1 (target only) & 0.971 & 0.916 & 0.767 & 0.654 & 0.888 & 0.509\\
OA-LPIPS & 0.973 & 0.976 & 0.949 & 0.928 & 0.963 & 0.835\\
NA-LPIPS & 0.961 & 0.974 & \textbf{0.969} & \textbf{0.968} & 0.967 & \textbf{0.889}\\
DOVCoh & 0.939 & 0.937 & 0.883 & 0.855 & 0.925 & 0.755\\
OA-MSE (warped MSE) & 0.786 & 0.796 & 0.777 & 0.773 & 0.787 & 0.626\\
NIQE & 0.736 & 0.724 & 0.779 & 0.850 & 0.725 & 0.842\\
MUSIQ & 0.609 & 0.634 & 0.724 & 0.821 & 0.630 & 0.884\\
\midrule
\emph{Oracle of ACE-D's estimand} & \emph{0.999} & \emph{0.988} & \emph{0.965} & \emph{0.936} & \emph{0.983} &
\emph{0.861}\\
\bottomrule
\end{tabular}
\end{table*}

Real blur events are about four times milder than in our first validation: the median estimated width at real
targets is 0.50\,px, against 1.9--2.0\,px. At matched severity (0.3\,px), DOVCoh's ranking accuracy fell to
$\tau=0.78$ (0.69--0.96), against 0.64 for OA, although it still rated smoothing worse than the identity in 0.97 of
targets, against 0.53 for OA. Across severities, LPIPS against an approximate reference (OA-LPIPS, NA-LPIPS) was the
strongest ground-truth-free baseline at mild to moderate blur, reaching $\tau$ of 0.87--1.00 against its own truth at
0.15--0.6\,px, and DOVCoh was the only credible protocol at 1.4\,px. No MSE, SSIM or no-reference protocol was credible
at any level. Warped-reference MSE and SSIM rated smoothing worse than the identity in at most 0.56 of targets, NIQE
and the Laplacian variance never rated the copied texture worse, and MUSIQ rated Real-ESRGAN better than the identity
in every target at every level, although under all four truths Real-ESRGAN was better in none of the targets at 0.15
and 0.3\,px.

The ground truths themselves disagree. The pooled $\tau$ between the full-field MSE truth and the LPIPS truth was 0.73,
0.73, 0.78 and 0.42 across the four levels, and at mild blur the MSE truth ranked the hallucinator third of ten
outputs. Even with ground truth, therefore, ``the best restorer'' depends on the criterion. This motivated endpoints
that do not choose a criterion, and the separate confirmatory test of fidelity reported in Section~\ref{sec:res-j}.

\subsection{Consensus pairs and the identifiability ceiling}
\label{sec:res-h}

Table~\ref{tab:h} reports consensus-pair accuracy in the pre-registered test on 72 Cholec80 videos (91--127 targets
per condition). Superiority of ACE-D over OA-LPIPS, the primary criterion, failed: the difference, computed before rounding, was $+0.005$
($-0.006$ to 0.015, 99\% CI) at 0.3\,px and $+0.015$ at 0.15\,px with a lower bound of 0.000. Non-inferiority held at
0.6\,px ($+0.012$, $-0.012$ to 0.038) and at 0.3\,px with JPEG ($+0.011$, $-0.005$ to 0.025). ACE-D's known answers were
1.000 in every cell (19--125 targets per cell), whereas OA-LPIPS accepted phase-scrambled detail under compression
(0.766 at JPEG 1.4\,px). Without deconvolution, the ablation ACE-S1 trailed OA-LPIPS by 0.060 at 0.3\,px, as
Proposition~\ref{prop:p1} predicts.

The estimand limits the margin that can be expected. At 0.3\,px, the oracle of ACE-D's estimand, its exact value
computed with the ground truth, scores 0.988, so even a perfect estimate of that estimand would beat OA-LPIPS (0.976)
by only 0.012. This is an empirical reference rather than a bound, since an estimator with the right bias could in
principle do better. At 1.4\,px the oracle (0.936) lies below NA-LPIPS (0.968):
most of the agreed detail there is sharper than every observation and is therefore not identifiable from
re-observations (Proposition~\ref{prop:p3}), whereas LPIPS credits it through its learned prior. The development
margin also shrank on test data, from $+0.023$ on about 24 development targets per level to $+0.005$. The two families,
however, track different criteria. Against the MSE truth, the pooled $\tau$ was 0.51--0.96 for ACE-D and 0.11--0.82
for OA-LPIPS, whereas against the LPIPS truth the order reversed. This split became the hypothesis of the fidelity test (Section~\ref{sec:res-j}).

\subsection{Real-data audit}
\label{sec:res-real}

\begin{figure*}[!t]
\centering
\includegraphics[width=\textwidth]{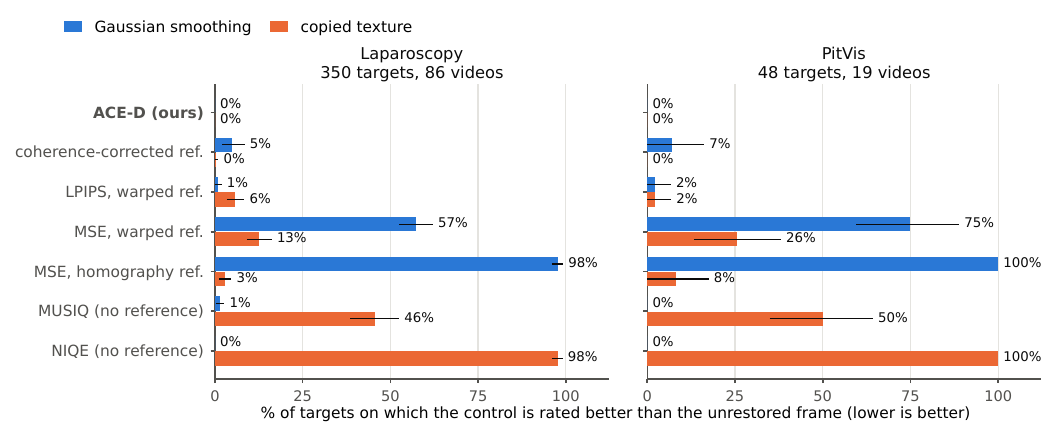}
\caption{Real-video audit with deliberately degraded controls. Share of real targets on which each protocol rates a
control (Gaussian smoothing of the unrestored frame, or texture copied from an unrelated video) as better than the
unrestored frame; lower shares indicate better rejection of deliberately degraded controls. The two controls are
different outputs, so their shares are not one failure rate. Bars are 95\% video-cluster bootstrap intervals; at a
share of zero the bootstrap interval is degenerate, and the text gives an exact bound instead. ``Warped ref.'':
reference warped onto the output, as in SurgClean; ``homography ref.'': reference aligned by a homography.}
\label{fig:real}
\end{figure*}

We audited 350 laparoscopic targets in 86 videos and 48 endonasal targets in 19 PitVis videos. The clips were enriched
for blur events, and the median estimated blur at the targets was 0.50\,px. The bias mechanism is visible on real
video: the difference between the uncorrected and the coherence-corrected re-observation scores correlates with
output sharpness, with Spearman coefficients of 0.93 in laparoscopy and 0.95 in PitVis. Without ground truth, the
only verdicts that can be checked on real video are those on outputs whose direction of error is expected by
construction. These deliberately degraded controls expose the protocols in current use (Fig.~\ref{fig:real}). MSE
against a warped reference, the SurgClean-style protocol, rated Gaussian smoothing an improvement in 57\% of
laparoscopic and 75\% of endonasal targets, and MSE against a homography-aligned reference did so in 98\% and 100\%.
NIQE preferred the copied texture in 98--100\% of targets and MUSIQ in about half. ACE-D rated neither control better
than the unrestored frame on any of the 398 targets. No such error was observed, which does not make its rate zero:
counting each video as one observation, which is conservative under clustering, the exact one-sided 95\% upper bound
on the share of videos with such an error is 3.4\% in laparoscopy (86 videos) and 15\% in PitVis (19 videos). The
coherence-corrected
reference alone did so in at most 7\%. LPIPS against a warped reference also caught both controls on most targets (at
most 6\% wrong), consistent with its strength at mild blur in Section~\ref{sec:res-severity}.

Every ACE-D score covers the whole field of view, because the target's own SURE is defined on every cell, but the
evidence behind it varies. The share of field-of-view cell--band entries on which the estimate drew on the
re-observation had a median of 41\% in laparoscopy (interquartile range 8--67\%) and 22\% in PitVis (0--47\%), and the
coherent term was available on a median of 11\% and 7\% of entries. Most of the remaining entries lie on bands on which
the re-observation was not detectably sharper than the target. There, fidelity is verified only up to the target's own
sharpness, and detail lost on those bands cannot be checked (Proposition~\ref{prop:p1}). This is why ACE-D reports its
coverage with each score.

\begin{figure}[!t]
\centering
\includegraphics[width=\columnwidth]{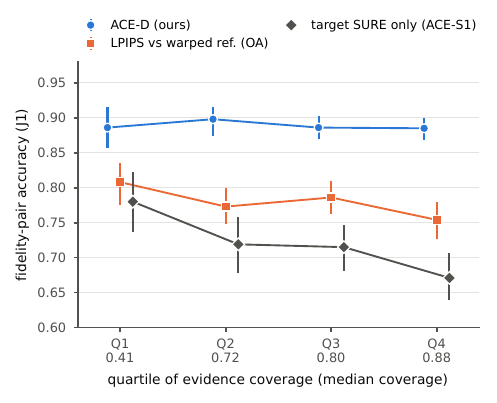}
\caption{Evidence coverage marks where the re-observation matters (post hoc; laparoscopic test runs, 1135 targets).
Fidelity-pair accuracy by quartile of evidence coverage, formed within each condition and pooled over the eight
conditions; bars are 99\% video-cluster bootstrap intervals. ACE-D's accuracy does not depend on coverage, whereas the
target-only SURE and LPIPS against a warped reference lose accuracy where more of the evidence comes from the
re-observation.}
\label{fig:coverage}
\end{figure}

What coverage says was examined post hoc on the laparoscopic test runs, with targets split into coverage quartiles
within each condition and pooled over the eight conditions (1135 targets; Fig.~\ref{fig:coverage}). Coverage did not mark where ACE-D itself was
more accurate: its fidelity-pair accuracy was 0.89--0.90 in every quartile. It marked where the re-observation
mattered. Targets with more coverage were harder for every estimator without it: from the lowest to the highest
quartile, ACE-S1 fell from 0.78 to 0.67 and OA-LPIPS from 0.81 to 0.75, so ACE-D's advantage over OA-LPIPS grew from
7.8 to 13.1 points (increase 5.3, 99\% CI 1.9--8.8). Coverage is therefore a statement of scope, namely how much of a
verdict rests on the re-observation rather than on the target alone, and not a confidence score.

To decide which restorers help, we counted only pairs of outputs whose margin exceeded the simulated pair error and
whose video-bootstrap support was at least 0.95. Among these, Real-ESRGAN was worse than the unrestored frame in both
domains, as was Restormer-defocus in laparoscopy, and every protocol that was credible at the nearest severity
corroborated these pairs. MSE against a warped or a homography-aligned reference, in contrast, ranked Real-ESRGAN
\emph{best} among the practical restorers, the opposite of the ground truth at matched severity. No tested restorer
showed a measurable fidelity gain over the unrestored frame on re-observed tissue at the real blur level, and the
ground truth at matched severity agrees. These verdicts rest on the re-observed tissue quantified above, which is
mostly central tissue and rarely instruments.

\subsection{Lossy compression}
\label{sec:res-codec}

\begin{figure*}[!t]
\centering
\includegraphics[width=\textwidth]{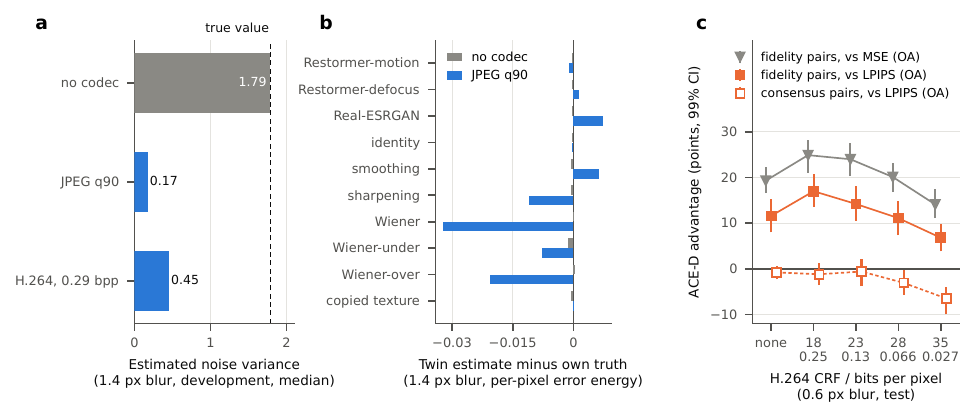}
\caption{Compression breaks the noise model, yet ACE-D kept its fidelity advantage under H.264 (exploratory).
(a) Median estimated luma noise variance at 1.4\,px blur without a codec, with JPEG at quality 90, and with H.264 at
the bit rate of Cholec80 (12 development clips). (b) Bias of the self-twin's estimate against its own truth for each
output, at 1.4\,px without and with JPEG; restorers that amplify noise are under-penalised under compression.
(c) H.264 bit-rate sweep on the 0.6\,px laparoscopic test clips: accuracy of ACE-D minus that of the warped-reference
protocols on fidelity pairs (filled markers) and on consensus pairs (open markers), with 99\% video-cluster bootstrap
intervals. CRF, constant rate factor; CRF 18 matches the bit rate of Cholec80.}
\label{fig:codec}
\end{figure*}

These analyses are exploratory. The mechanism and the attempted fixes were examined on development data, two checks
on test data are descriptive, and the H.264 bit-rate sweep on the test clips was fixed in the design log before it
was run. The noise estimate collapses under lossy coding
(Fig.~\ref{fig:codec}a). On the development clips at 1.4\,px, the median estimated luma noise variance was 1.79
without a codec, equal to the true value, but 0.17 with JPEG at quality 90 and 0.45 with H.264 at the bit rate of
Cholec80 (0.29 bits per pixel); on the test clips the medians were 1.62 without JPEG and 0.17 with it. The estimator relies on the finest frequencies,
which the codec quantises away, while in the bands that matter the noise survives; under H.264 the coding error even
exceeds the sensor noise, by 1.6--6.2 times from the second-finest pyramid scale onwards.

As a consequence, restorers that amplify noise are under-penalised (Fig.~\ref{fig:codec}b). Both the target's SURE and
the twin underestimated the error of Wiener deconvolution, of its over-estimated variant and of sharpening, and a
per-band rescaling of the twin's Stein term explained 98.5\% of the variance of its restorer-dependent bias. On the
test data, a Wiener variant was the truly worse output that ACE-D rated better in 384 of its 659 consensus-pair errors
at JPEG 1.4\,px. This single mechanism therefore produces both ACE-D's consensus loss in that condition and the
self-twin's failed validity check. We found no ground-truth-free fix. Neither a per-band noise floor nor white noise
at a robust level recovered the needed scale, because in the finest bands the remaining error is the codec's removal
of content, which the decoded frames do not reveal.

How much ranking accuracy does this cost? We repeated the 0.6\,px laparoscopic fidelity test with the same clips, blur
and noise, but encoded each degraded clip with H.264 at constant rate factors (CRF) of 18, 23, 28 and 35, giving
median rates from 0.25 to 0.027 bits per pixel; CRF 18 is close to the bit rate of Cholec80 (0.29 bits per pixel). The median noise estimate
fell from 2.17 without a codec to 0.73 at CRF 18 and 0.34 at CRF 35. ACE-D's fidelity-pair accuracy nevertheless
stayed between 0.89 and 0.90 at every rate, against 0.87 without a codec, and its advantage over OA-LPIPS remained
above zero throughout (Fig.~\ref{fig:codec}c): 17.0 points at CRF 18 (99\% CI 13.6--20.8), 14.2 at CRF 23, 11.1 at
CRF 28 and 6.8 at CRF 35 (3.8--9.9). Its advantages over NA-LPIPS and over warped MSE also had intervals above zero
at every rate. By the reading fixed in advance, H.264 down to CRF 35 lies within ACE-D's operating range at this blur.
The advantage narrowed because the perceptual protocols gained, not because ACE-D lost. Strong coding removes much of
the fine detail on which fidelity and perception disagree, and on the remaining disagreement pairs OA-LPIPS sided with
fidelity in 62\% at CRF 35, against 17\% without a codec. The cost of compression appeared on the consensus pairs
instead. There, ACE-D was level with OA-LPIPS at CRF 18 and 23 but fell behind it at CRF 28, by 3.1 points (99\% CI
0.3--5.7), and at CRF 35, by 6.5 points (4.1--10.0). Against the per-band error truth, its advantage over OA-LPIPS
fell from 10.2 points at CRF 18 to $-1.5$ ($-4.3$ to 1.1) at CRF 35. Because targets are selected and excluded on the
coded frames, 128--137 targets entered at each rate against 149 without a codec, and only 21 were selected at every
rate. On these 21, ACE-D's advantage over OA-LPIPS was 15--21 points up to CRF 28, with intervals above zero, and 5.0
points at CRF 35 ($-1.3$ to 11.4). A similar narrowing on this subset suggests that the trend is not driven solely by
differences in target selection, and comparisons across rates remain descriptive. The \hyperref[sec:supp]{Supplementary Material} tabulates every quantity of the sweep.

The same issue affects real video. On the H.264 clips of the real-data audit, the noise estimates were 0.23, 0.93 and
2.40 at the 10th, 50th and 90th percentiles, and an underestimated noise level favours outputs that pass noise
through. The audit's verdicts against Real-ESRGAN and Restormer-defocus, however, are corroborated by the LPIPS
protocols, which use no noise model, and the last place of Wiener deconvolution in ACE-D's real-data ranking runs
against the direction of the bias.

\subsection{Exploratory extension: the self-twin}
\label{sec:res-twin}

\begin{table}[!t]
\centering
\caption{Pre-registered self-twin criteria (99\% CIs; 88 videos). I1--I4 concern consensus-pair accuracy, I5 the
known answers and I6 Kendall $\tau$ against the twin's own estimand.}
\label{tab:i}
\scriptsize
\setlength{\tabcolsep}{3pt}
\begin{tabular}{p{0.44\columnwidth}p{0.33\columnwidth}c}
\toprule
Criterion & Test value & Result\\
\midrule
I1: mean ACE-T $-$ ACE-D, four content-loss conditions & $+0.017$ [0.009, 0.024] & pass\\
I2: each of the four & $-0.002$ / $+0.010$ / $+0.033$ / $+0.024$ & 2 of 4\\
I3: ACE-Tfull $-$ ACE-D, JPEG 1.4\,px & $+0.050$ [0.025, 0.079] & pass\\
I4: non-inferiority, margin $-0.01$ & lower bounds $\ge-0.007$ & pass\\
I5: known answers & 1.000 in 32 cells & pass\\
I6: $\tau$ against own truth $\ge0.9$ & 0.822 (ACE-T, JPEG 1.4\,px); others 0.956--1.000 & fail\\
\bottomrule
\end{tabular}
\end{table}

The self-twin test ran on the same data under criteria fixed beforehand (Table~\ref{tab:i}). Its main claim required
I1, I4, I5 and I6. Because I6 failed in one of 16 cells, the main claim is \emph{not} established, and neither are the
per-condition and compression claims, which also require I6. The primary improvement nevertheless held on new data:
averaged over the conditions where blur removed content, the twin ordered restorers more accurately than ACE-D by 1.7
points (2.3 in development). The gain was concentrated where ACE-D is weakest, under motion misspecification
($+2.4$) and heavy compression ($+3.3$, and $+5.0$ for the full twin). The claim failed on the validity check:
under heavy compression, the hybrid stopped tracking its own estimand, and three of its four discordant pairs involved
Wiener deconvolution, whose error it underestimated (0.432 against 0.479). Outside that cell, its accuracy was within
0.002 of the oracle of its own estimand in every condition, and its $\tau$ against that estimand was 0.956--1.000,
against $-0.02$ to 0.47 for ACE-D. By the pre-registered rule, we do not claim that the self-twin improves on ACE-D,
either in general or in any single condition.

\section{Discussion}
\label{sec:discussion}

\subsection{What re-observations can verify}
Under unknown blur, re-observations verify fidelity relative to the sharpest observed transfer, and no further
(Proposition~\ref{prop:p3}). Within that limit, ACE-D ordered restorers by pixel fidelity more accurately than LPIPS
or mean squared error against a warped reference. The advantage held among practical restorers alone, and it was larger
at stronger blur: 4.6 points over OA-LPIPS at 0.3\,px, 11.6 at 0.6\,px and, descriptively, 22.3 at 1.4\,px (5.5 at
0.15\,px). On the pairs where
all ground-truth criteria agree, ACE-D was level with LPIPS at mild blur and behind it at heavy blur. There, most of the
agreed detail is sharper than every observation. LPIPS credits that detail through a learned prior, which
re-observations cannot do.

The two families therefore measure different properties. ACE-D asks whether an output is faithful to what the video
shows. LPIPS against a reference asks whether the output looks like a sharp frame. The difference is large rather than
marginal. Where the MSE and LPIPS ground truths disagreed, ACE-D sided with fidelity in about two thirds of output
pairs, and the LPIPS protocols sided with perception in about four fifths or more. A single ground-truth-free score
therefore hides which of the two properties it reports. For surgical restoration, fidelity is a clinically relevant
concern, because a convincing but invented vessel or tissue margin is the failure that matters.

\subsection{Pixel fidelity and anatomical fidelity}
What ACE-D estimates, and what we validated, is pixel fidelity: agreement with the scene in the mean-squared sense,
up to the sharpest observation. Pixel fidelity is not the same as anatomical fidelity. An output that keeps a thin
vessel but shifts its edge slightly can have a larger squared error than one that removes the vessel. At mild blur,
the MSE truth even ranked the hallucinating output third of ten. Our evidence therefore supports pixel-fidelity
claims, together with known-answer tests that target typical anatomical failures: smoothing, copied texture and
scrambled phase.

The downstream truth we tested, the change of a binary instrument segmentation, sided with neither criterion. At these
blur levels it is too coarse to show which criterion matters for downstream use. Structural truths for vessels and
tissue boundaries would be the natural next test of whether pixel-fidelity estimates track anatomical correctness.
They would need structure annotations or a controlled insertion and removal of anatomical detail, which are beyond
this study.

\subsection{Recommendations for evaluating surgical video restoration}
Our results suggest six practical rules.
\begin{enumerate}
\item Do not use MSE, PSNR or SSIM against warped neighbouring frames as evidence of fidelity. They reward blur and,
on real video, rate smoothing an improvement. LPIPS against a warped reference is a credible perceptual criterion, but not a fidelity
criterion.
\item Do not use no-reference metrics to judge fidelity. MUSIQ rated Real-ESRGAN better than the unrestored frame in
every simulated target, and NIQE rated copied texture an improvement in nearly every real target.
\item Include deliberately degraded controls, such as Gaussian smoothing, copied texture and phase-scrambled detail.
They need no ground truth and cost one restorer run each, and a protocol that rates them as improvements should not be
trusted on the data at hand.
\item Report fidelity and perception separately, together with the pairs of outputs on which they disagree.
\item Report evidence coverage. On our real data, re-observation evidence covered a minority of the cell--band
entries, and its coherent part lay mostly on central tissue and rarely on instruments; scores should not be read as
statements about the rest.
\item Report the codec. Treat conclusions from SURE-type estimators about restorers that amplify noise with caution
when the video is strongly compressed.
\end{enumerate}

\subsection{Lossy compression as a practical limitation}
Clinical archives are compressed lossily, and lossy coding breaks the white Gaussian noise model on which SURE-type
corrections rely. With JPEG at the blur of heavy events, the standard noise estimate fell about tenfold. With H.264 at the bit
rate of Cholec80 it fell about fourfold, and the coding error exceeded the sensor noise in most pyramid bands. The
corrections then under-penalise restorers that amplify noise. This one mechanism explains ACE-D's consensus loss at
JPEG 1.4\,px, the self-twin's failed validity check, and the concentration of both estimators' errors on Wiener
deconvolution. Its effect on ranking by fidelity was nevertheless limited. Under H.264 from the bit rate of Cholec80
down to a tenth of it, ACE-D ordered restorers by fidelity more accurately than every warped-reference protocol, and
the cost of compression appeared on consensus pairs at the two lowest rates (Section~\ref{sec:res-codec}). Compression
therefore narrows what ACE-D can verify rather than invalidating it. The sweep covered a single blur level, however,
and a codec-aware noise model, or a twin re-encoded with the target's codec, remains the natural extension. For
validation studies, video recorded with less compression would remove the limitation.

\subsection{The self-twin}
We report the self-twin as an exploratory extension, because its pre-registered claim was not established. It met
its primary endpoint, improving consensus-pair accuracy over ACE-D by 1.7 points where blur removed content, with a
99\% confidence interval above zero. It failed the validity check in one of 16 condition-by-estimator cells. What it
offers is conditioning: outside the failing cell, its accuracy was within 0.002 of the oracle of its own estimand.
Exact re-degradation is a known construction in learning from noisy data and in remote-sensing evaluation. Its use
to evaluate restorers under blur, with a kernel estimated without ground truth, merits a dedicated test on compressed
video.

\subsection{What pre-registration changed}
Development margins shrank on test data. ACE-D's consensus-pair margin over OA-LPIPS fell from $+0.023$ to $+0.005$,
and the self-twin reproduced its mean effect but not its per-condition effects at 0.6 and 1.4\,px. The fidelity margins
replicated. A study with one data split and endpoints chosen after the fact would not have revealed these differences.
For ground-truth-free evaluation the lesson is practical. A protocol must be validated against ground truth on data not
used to design it, with endpoints that do not presuppose which notion of ``better'' is right.

\subsection{Limitations}
The confirmatory degradations were simulated: a log-normal blur track matched to measured in-vivo blur, motion and
spatially varying misspecification, JPEG compression and a single noise level; H.264 was examined in exploratory
analyses only. The ten outputs comprised three learned restorers, four classical filters, the unrestored frame and two
controls. No desmoking method was evaluated, and smoke lies outside the observation model. Re-observation evidence
covers only part of the real field of view and rarely includes instruments, and the only anatomical truth tested,
instrument segmentation, is coarse. The frozen relative transfer assumes that a target and its reference are equally
exposed; a 10\% change of brightness biased it by 0.05--0.08, and a low-pass normalisation that removes this bias was
tested only after the confirmatory tests, although it did not change any verdict. PitVis was analysed descriptively, with 21 test videos. Finally, the last
confirmatory stage drew its clips from videos that had contributed clips to earlier tests, although always at least
ten clip lengths away from them.

\section{Conclusion}
\label{sec:conclusion}

Neighbouring frames that see the same tissue more sharply allow the pixel fidelity of a surgical video restoration
to be estimated without ground truth, up to the sharpest observed transfer. This works only if registration-induced
bias and noise are corrected. Uncorrected, mean squared error against a warped frame rewards blur, and the frame's own
evidence prefers removing detail to restoring it. With both corrections, ACE-D was validated on new data. It
measures a different property from perceptual metrics, the difference is large, and alongside each score it reports
the share of the image that the evidence supports. Lossy compression breaks its noise model, yet at 0.6\,px blur and
under H.264 down to a tenth of the bit rate of Cholec80, ACE-D still ordered restorers by fidelity more accurately
than the warped-reference protocols in current use.

\section*{Data and code availability}
All videos come from public datasets: Cholec80 \citep{twinanda2017endonet}, HeiChole \citep{wagner2023heichole} and
PitVis \citep{das2025pitvis}. The code, the pre-registration log with every frozen criterion, and the result files will
be made publicly available upon publication. They are available to reviewers on request.

\section*{CRediT authorship contribution statement}
\textbf{Bowen Xiang:} Conceptualization, Methodology, Software, Validation, Formal analysis, Investigation, Data
curation, Visualization, Project administration, Funding acquisition, Writing~--~original draft, Writing~--~review
\& editing.
\textbf{Xiao Yu:} Validation, Writing~--~review \& editing.
\textbf{Mingze Xu:} Validation, Writing~--~review \& editing.
\textbf{Sunny Gu:} Validation, Writing~--~review \& editing.
\textbf{Yingxu Hao:} Validation, Writing~--~review \& editing.
\textbf{Haoran Zhang:} Conceptualization, Validation, Writing~--~review \& editing.

\section*{Funding}
This work was supported by Vanderbilt University's Innovation Catalyst Fund. The content is solely the responsibility
of the authors and does not necessarily represent the official views of Vanderbilt University. The funder had no role
in the study design, in the collection, analysis and interpretation of data, in the writing of the report, or in the
decision to submit the article for publication.

\section*{Acknowledgements}
We thank the teams who made the Cholec80, HeiChole and PitVis datasets publicly available.

\section*{Declaration of generative AI and AI-assisted technologies in the manuscript preparation process}
During the preparation of this work the authors used Claude (Anthropic) to assist with programming the analysis and
plotting code and with language editing of the manuscript. After using this tool, the authors reviewed and edited the
content as needed and take full responsibility for the content of the published article.

\section*{Declaration of competing interest}
The authors declare that they have no known competing financial interests or personal relationships that could have
appeared to influence the work reported in this paper.

\clearpage
\onecolumn
\phantomsection
\label{sec:supp}
\section*{Supplementary Material}
\setcounter{section}{0}\setcounter{table}{0}\setcounter{figure}{0}
\renewcommand{\thesection}{S\arabic{section}}\renewcommand{\theHsection}{S\arabic{section}}
\renewcommand{\thetable}{S\arabic{table}}\renewcommand{\theHtable}{S\arabic{table}}
\renewcommand{\thefigure}{S\arabic{figure}}\renewcommand{\theHfigure}{S\arabic{figure}}

This supplement documents the pre-registration record, the frozen confirmatory criteria with every estimate and
interval, the full per-condition results of the fidelity and self-twin tests for both domains, the exploratory
analyses added after the tests, and implementation details. All tables in Sections~\ref{sec:s-j} and~\ref{sec:s-i} were generated by a script directly from the frozen
result files, without recomputation or manual transcription.

\section{Pre-registration record}
\label{sec:s-prereg}

The design log is a version-controlled document in which every design, every set of criteria and every result was
committed before the next step. Table~\ref{tab:s-record} lists the confirmatory and descriptive stages of the
programme with the commits at which their designs were frozen and their results recorded. Commit identifiers refer
to the repository that will be released with the paper. In every confirmatory and descriptive stage, the freezing
commit precedes the selection, degradation and evaluation of the test clips on which the stage was evaluated; the
source videos themselves are public. The exploratory analyses at the bottom of
the table were added after the tests: those that required new runs (the H.264 sweep and the two tests of the relative
transfer) were fixed in the log before they were run, and the others reanalyse frozen outputs.

\begin{table}[!htb]\centering\small
\caption{Pre-registration record. Dates are in 2026. Freeze: commit at which design and criteria were fixed. Result:
commit at which the outcome was recorded. All test runs were executed once.}
\label{tab:s-record}
\setlength{\tabcolsep}{4pt}
\begin{tabular}{p{3.9cm} p{2.6cm} p{2.3cm} p{5.6cm}}
\toprule
Stage (main text) & Freeze & Result & Outcome\\
\midrule
First re-observation test (6.1) & 97588b7, 21 Nov & adf7e1c, 21 Nov & Ranking criterion failed ($\tau$ 0.43 $<$ 0.8)\\
Coherence correction, re-test (6.1) & c04ee25, 21 Nov & 6d91462, 21 Nov & Passed on fresh clips ($\tau$ 1.00 vs 0.43)\\
Learned restorers, misspecification (6.1) & 41247ff, 21 Nov & -- & Descriptive\\
Real-data audit (6.6) & c367b4d, 21 Nov & bb9d922, 21 Nov & Descriptive endpoints R1--R6\\
Severity-matched control (6.4) & bb9d922, 21 Nov & 3606669, 21 Nov & Descriptive\\
Standard baselines, severity sweep (6.4) & 80c15d0, 21 Nov & acfb760, 21 Nov & Descriptive\\
Consensus-pair test of ACE-D (6.5) & df260fb, 21 Nov & dd37374, 22 Nov & Superiority failed; non-inferiority and known answers passed\\
Fidelity test (6.2) & c94c43d, 22 Nov; run frozen at 3bbd449 & 268fc69, 23 Nov & All five criteria passed\\
Self-twin test (6.8) & 3bbd449, 22 Nov & 6080b99, 23 Nov & Main claim not established (I6 failed)\\
Compression diagnosis (6.7) & post hoc & d04babe, 23 Nov & Exploratory\\
Ablation, practical restorers, real-data controls (6.2, 6.6) & post hoc & 2a10720, 23 Nov & Exploratory\\
H.264 bit-rate sweep (6.7) & a334b97, 23 Nov & 724173e, 23 Nov & Exploratory; fidelity advantage above zero to CRF 35\\
Relative-transfer accuracy (6.3) & b43e995, 23 Nov & 724173e, 23 Nov & Exploratory; robust to geometry, not to gain\\
Exposure normalisation (6.3) & 41e45c1, 816dc1c, 23 Nov & 3319ccf, 23 Nov & Exploratory; no verdict changed\\
Same-reference control, coverage, H.264 common targets (6.2, 6.6, 6.7) & 41e45c1, 23 Nov & 3319ccf, 23 Nov & Post hoc\\
\bottomrule
\end{tabular}
\end{table}

\paragraph{Incidents and deviations}
Two incidents occurred during the final test, and both were handled under rules written before the test. First, a
computer restart interrupted the PitVis run at 1.4\,px after 18 of 21 clips. Under the pre-registered crash rule, the
partial output was set aside unopened and the run was repeated from scratch with the same seed; the first clip and its
targets reproduced exactly, and the incident was logged before any result was read. Second, two designated videos contributed no test clip. In Cholec80
video19, none of the clips drawn by the frozen selection passed the exclusion rule and the clip-length check; the
selection skips such a source silently, as it did in development. In PitVis video\_19, the frozen pipeline detected no
image circle in the selected clip and skipped it, so the PitVis pool has 21 of the 22 designated videos. No other
change was made to any frozen design.

\section{Frozen confirmatory criteria}
\label{sec:s-criteria}

\begin{figure}[!htb]
\centering
\includegraphics[width=\textwidth]{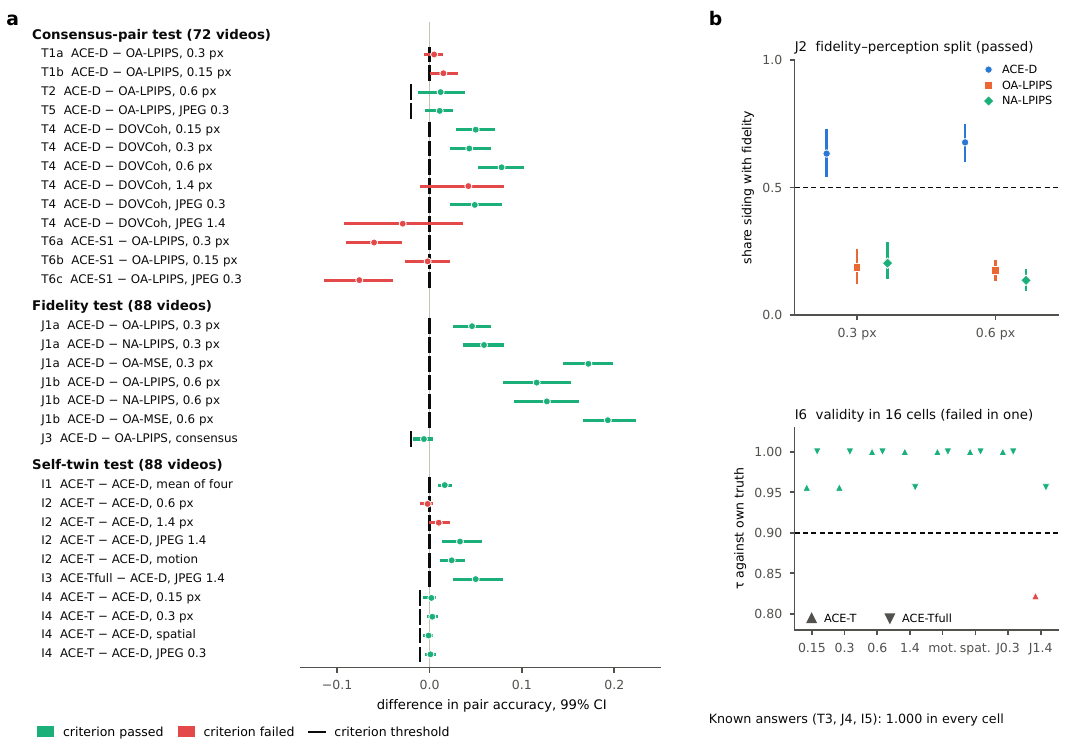}
\caption{Every confirmatory outcome. (a) Each interval criterion of the three confirmatory tests: the estimate (dot)
and 99\% cluster-bootstrap confidence interval (bar) of the difference in pair accuracy, against the criterion's own
threshold (black tick; 0 for superiority, $-0.02$ or $-0.01$ for non-inferiority). Green: criterion passed; red:
failed. (b) The two criteria that are not differences: the share of disagreement pairs that each protocol resolves in
favour of fidelity (J2; threshold 0.5), and the Kendall $\tau$ of the self-twin estimators against their own truth in
all 16 condition-by-estimator cells (I6; threshold 0.9). Known-answer criteria (T3, J4, I5) scored 1.000 in every
cell.}
\label{fig:s-criteria}
\end{figure}

Table~\ref{tab:s-criteria} lists every confirmatory criterion of the consensus-pair, fidelity and self-twin tests,
with its outcome (the two earlier re-observation tests are reported in Section~6.1 of the main text), and
Fig.~\ref{fig:s-criteria} shows the estimate and interval behind each one. Each criterion was evaluated once, at the
level stated. A claim was made only if all of the criteria it required held.

\begin{table}[!htb]\centering\small
\caption{Confirmatory criteria and outcomes. CIs are cluster-bootstrap intervals over videos (2000 resamples) at 99\%
(Bonferroni-adjusted in the consensus-pair test).}
\label{tab:s-criteria}
\setlength{\tabcolsep}{4pt}
\begin{tabular}{l p{10.6cm} l}
\toprule
Criterion & Definition & Outcome\\
\midrule
\multicolumn{3}{l}{\emph{Consensus-pair test (72 Cholec80 videos)}}\\
T1a & ACE-D $-$ OA-LPIPS on consensus pairs, 0.3\,px: CI above 0 & fail\\
T1b & The same at 0.15\,px & fail (lower bound 0.000)\\
T2 & Non-inferiority at 0.6\,px: lower bound $>-0.02$ & pass\\
T3 & ACE-D known-answer accuracy $\ge0.9$ in every cell & pass\\
T4 & ACE-D $-$ DOVCoh: lower bound $>0$ at every level & fail (1.4\,px, JPEG 1.4)\\
T5 & Non-inferiority at 0.3\,px with JPEG: lower bound $>-0.02$ & pass\\
T6a--c & ACE-S1 $-$ OA-LPIPS above 0 at 0.3\,px, 0.15\,px and 0.3\,px with JPEG & fail\\
\midrule
\multicolumn{3}{l}{\emph{Fidelity test (88 laparoscopic videos)}}\\
J1a & At 0.3\,px, ACE-D $-$ OA-LPIPS, ACE-D $-$ NA-LPIPS and ACE-D $-$ OA-MSE on fidelity pairs: CIs above 0 & pass\\
J1b & The same at 0.6\,px & pass\\
J2 & At 0.3 and 0.6\,px: ACE-D's share on disagreement pairs above 0.5; OA-LPIPS's and NA-LPIPS's below 0.5 & pass\\
J3 & At 0.3\,px: lower bound of ACE-D $-$ OA-LPIPS on consensus pairs $>-0.02$ & pass\\
J4 & ACE-D known-answer accuracy $\ge0.9$ in every cell with at least 5 targets & pass\\
\midrule
\multicolumn{3}{l}{\emph{Self-twin test (same 88 videos)}}\\
I1 & Mean of ACE-T $-$ ACE-D over 0.6\,px, 1.4\,px, JPEG 1.4\,px and 0.6\,px motion: lower bound $>0$ & pass\\
I2 & Each of these four conditions alone: lower bound $>0$ & 2 of 4\\
I3 & ACE-Tfull $-$ ACE-D at JPEG 1.4\,px: lower bound $>0$ & pass\\
I4 & At 0.15, 0.3, 0.6 spatial and JPEG 0.3: lower bound of ACE-T $-$ ACE-D $>-0.01$ & pass\\
I5 & ACE-T known-answer accuracy $\ge0.9$ in every cell with at least 5 targets & pass\\
I6 & Kendall $\tau$ of ACE-T and ACE-Tfull against their own truth $\ge0.9$ in every condition & fail\\
\bottomrule
\end{tabular}
\end{table}

The claim rules were also fixed in advance. ACE-D's fidelity claim required J1a, J1b and J4; the fidelity--perception
split required J2; non-inferiority on consensus pairs required J3. The self-twin's main claim required I1, I4, I5 and
I6; claims about single conditions additionally required the corresponding I2, and the compression claim required I3
and I6. Because I6 failed, no self-twin claim is made in the main text.

\section{Fidelity test: all conditions}
\label{sec:s-j}

\begin{figure}[!htb]
\centering
\includegraphics[width=\textwidth]{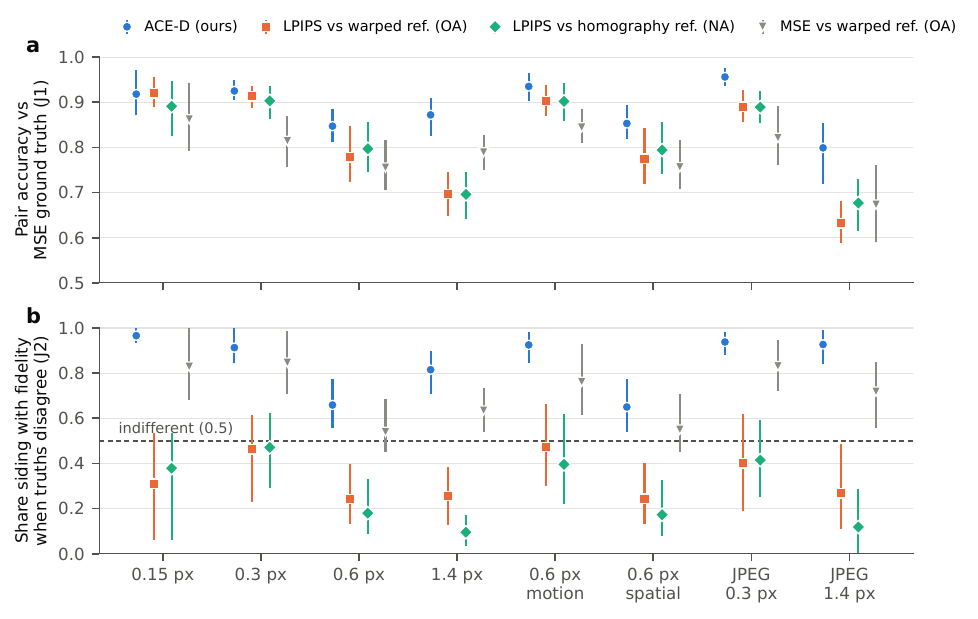}
\caption{Fidelity endpoints on the PitVis test videos (21 videos; descriptive). Panels as in the main-text figure for
the laparoscopic pool: (a) pair accuracy against the MSE truth (J1); (b) share of disagreement pairs ordered as the
MSE truth (J2). Bars are 99\% cluster-bootstrap CIs over videos. With 11--38 targets per condition, intervals are
wide.}
\label{fig:s-pit}
\end{figure}

Tables~\ref{tab:s-j1-lap} and~\ref{tab:s-j2-lap} give the fidelity endpoints for all eight conditions of the
laparoscopic pool; only the 0.3 and 0.6\,px conditions were confirmatory. Tables~\ref{tab:s-j1-pit}
and~\ref{tab:s-j2-pit} and Fig.~\ref{fig:s-pit} give the same endpoints for PitVis, which was descriptive. ACE-T and
ACE-Tfull are the self-twin estimators; DOVCoh is the coherence-corrected re-observation estimator.

\begin{table*}[!htb]\centering\scriptsize
\caption{Fidelity test, laparoscopic pool (88 videos): J1, pair accuracy against the full-field MSE truth. $n$: targets. Bold: highest accuracy in each condition.}
\label{tab:s-j1-lap}
\setlength{\tabcolsep}{2.5pt}
\begin{tabular}{l r cccccccc}
\toprule
Condition & $n$ & ACE-D & ACE-T & ACE-Tfull & DOVCoh & OA-LPIPS & NA-LPIPS & OA-MSE & NA-MSE\\
\midrule
0.15\,px & 113 & \textbf{0.953} & 0.951 & 0.943 & 0.855 & 0.898 & 0.881 & 0.747 & 0.642\\
0.3\,px & 137 & \textbf{0.903} & 0.896 & 0.887 & 0.850 & 0.857 & 0.844 & 0.731 & 0.618\\
0.6\,px & 149 & \textbf{0.870} & 0.857 & 0.852 & 0.836 & 0.754 & 0.743 & 0.677 & 0.540\\
1.4\,px & 141 & 0.880 & \textbf{0.882} & 0.873 & 0.852 & 0.657 & 0.644 & 0.680 & 0.494\\
motion & 152 & 0.908 & \textbf{0.925} & 0.923 & 0.792 & 0.868 & 0.865 & 0.765 & 0.644\\
spatial & 152 & \textbf{0.862} & 0.851 & 0.847 & 0.833 & 0.757 & 0.743 & 0.675 & 0.539\\
JPEG 0.3 & 148 & \textbf{0.924} & 0.915 & 0.907 & 0.843 & 0.834 & 0.822 & 0.719 & 0.613\\
JPEG 1.4 & 143 & 0.814 & 0.825 & \textbf{0.826} & 0.805 & 0.598 & 0.598 & 0.556 & 0.375\\
\bottomrule
\end{tabular}
\end{table*}

\begin{table*}[!htb]\centering\scriptsize
\caption{Fidelity test, laparoscopic pool (88 videos): differences in J1 (ACE-D minus each protocol), J2 shares (MSE-truth side of disagreement pairs) and J3 (consensus pairs, ACE-D minus OA-LPIPS); 99\% CIs.}
\label{tab:s-j2-lap}
\setlength{\tabcolsep}{2.5pt}
\begin{tabular}{l c c c r c c c}
\toprule
Condition & J1: $-$OA-LPIPS & J1: $-$NA-LPIPS & J1: $-$OA-MSE & pairs & J2: ACE-D & J2: OA-LPIPS & J3: $-$OA-LPIPS\\
\midrule
0.15\,px & 0.055 [0.039, 0.068] & 0.072 [0.055, 0.089] & 0.206 [0.176, 0.236] & 320 & 0.812 [0.732, 0.875] & 0.138 [0.081, 0.203] & 0.001 [$-$0.010, 0.012]\\
0.3\,px & 0.046 [0.025, 0.066] & 0.059 [0.036, 0.081] & 0.172 [0.144, 0.199] & 615 & 0.633 [0.547, 0.726] & 0.187 [0.128, 0.255] & $-$0.006 [$-$0.018, 0.004]\\
0.6\,px & 0.116 [0.080, 0.153] & 0.127 [0.091, 0.162] & 0.193 [0.166, 0.224] & 1275 & 0.677 [0.605, 0.743] & 0.174 [0.139, 0.212] & $-$0.008 [$-$0.023, 0.007]\\
1.4\,px & 0.223 [0.189, 0.255] & 0.236 [0.199, 0.273] & 0.200 [0.159, 0.241] & 1586 & 0.818 [0.756, 0.877] & 0.170 [0.124, 0.226] & $-$0.018 [$-$0.047, 0.015]\\
motion & 0.040 [0.020, 0.062] & 0.043 [0.022, 0.065] & 0.143 [0.116, 0.169] & 625 & 0.861 [0.801, 0.911] & 0.312 [0.251, 0.386] & $-$0.039 [$-$0.059, $-$0.022]\\
spatial & 0.105 [0.069, 0.144] & 0.119 [0.086, 0.154] & 0.186 [0.154, 0.217] & 1290 & 0.664 [0.592, 0.727] & 0.180 [0.144, 0.216] & $-$0.014 [$-$0.031, 0.007]\\
JPEG 0.3 & 0.089 [0.071, 0.109] & 0.101 [0.081, 0.125] & 0.205 [0.174, 0.237] & 785 & 0.787 [0.724, 0.854] & 0.211 [0.155, 0.271] & 0.000 [$-$0.013, 0.011]\\
JPEG 1.4 & 0.216 [0.170, 0.256] & 0.216 [0.173, 0.253] & 0.258 [0.199, 0.308] & 1636 & 0.878 [0.820, 0.924] & 0.193 [0.123, 0.271] & $-$0.081 [$-$0.136, $-$0.027]\\
\bottomrule
\end{tabular}
\end{table*}

\begin{table*}[!htb]\centering\scriptsize
\caption{Fidelity test, PitVis (21 videos; descriptive): J1, pair accuracy against the full-field MSE truth. $n$: targets. Bold: highest accuracy in each condition.}
\label{tab:s-j1-pit}
\setlength{\tabcolsep}{2.5pt}
\begin{tabular}{l r cccccccc}
\toprule
Condition & $n$ & ACE-D & ACE-T & ACE-Tfull & DOVCoh & OA-LPIPS & NA-LPIPS & OA-MSE & NA-MSE\\
\midrule
0.15\,px & 11 & 0.918 & 0.916 & 0.907 & 0.889 & \textbf{0.920} & 0.891 & 0.862 & 0.751\\
0.3\,px & 32 & \textbf{0.925} & 0.916 & 0.914 & 0.885 & 0.913 & 0.903 & 0.814 & 0.715\\
0.6\,px & 37 & 0.847 & \textbf{0.851} & 0.840 & 0.838 & 0.778 & 0.797 & 0.755 & 0.684\\
1.4\,px & 31 & \textbf{0.872} & 0.866 & 0.856 & 0.846 & 0.697 & 0.696 & 0.789 & 0.685\\
motion & 38 & 0.935 & \textbf{0.944} & 0.935 & 0.806 & 0.903 & 0.902 & 0.844 & 0.774\\
spatial & 37 & \textbf{0.853} & 0.849 & 0.838 & 0.836 & 0.775 & 0.794 & 0.756 & 0.691\\
JPEG 0.3 & 30 & \textbf{0.956} & 0.952 & 0.933 & 0.894 & 0.890 & 0.889 & 0.821 & 0.725\\
JPEG 1.4 & 33 & 0.799 & \textbf{0.827} & 0.819 & 0.760 & 0.632 & 0.677 & 0.673 & 0.617\\
\bottomrule
\end{tabular}
\end{table*}

\begin{table*}[!htb]\centering\scriptsize
\caption{Fidelity test, PitVis (21 videos; descriptive): differences in J1 (ACE-D minus each protocol), J2 shares (MSE-truth side of disagreement pairs) and J3 (consensus pairs, ACE-D minus OA-LPIPS); 99\% CIs.}
\label{tab:s-j2-pit}
\setlength{\tabcolsep}{2.5pt}
\begin{tabular}{l c c c r c c c}
\toprule
Condition & J1: $-$OA-LPIPS & J1: $-$NA-LPIPS & J1: $-$OA-MSE & pairs & J2: ACE-D & J2: OA-LPIPS & J3: $-$OA-LPIPS\\
\midrule
0.15\,px & $-$0.002 [$-$0.031, 0.046] & 0.027 [$-$0.012, 0.051] & 0.056 [0.003, 0.133] & 29 & 0.966 [0.933, 1.000] & 0.310 [0.062, 0.533] & $-$0.040 [$-$0.087, 0.000]\\
0.3\,px & 0.011 [$-$0.013, 0.039] & 0.021 [$-$0.009, 0.063] & 0.110 [0.065, 0.164] & 104 & 0.913 [0.843, 1.000] & 0.462 [0.230, 0.613] & $-$0.010 [$-$0.026, 0.008]\\
0.6\,px & 0.070 [0.016, 0.121] & 0.051 [0.003, 0.098] & 0.093 [0.050, 0.131] & 267 & 0.659 [0.559, 0.775] & 0.243 [0.131, 0.397] & $-$0.010 [$-$0.044, 0.038]\\
1.4\,px & 0.175 [0.120, 0.228] & 0.176 [0.119, 0.232] & 0.083 [0.029, 0.127] & 325 & 0.815 [0.706, 0.900] & 0.255 [0.128, 0.383] & $-$0.036 [$-$0.088, 0.013]\\
motion & 0.032 [0.000, 0.065] & 0.033 [$-$0.001, 0.070] & 0.091 [0.049, 0.134] & 159 & 0.925 [0.844, 0.982] & 0.472 [0.298, 0.662] & $-$0.032 [$-$0.064, $-$0.010]\\
spatial & 0.078 [0.022, 0.134] & 0.059 [0.011, 0.109] & 0.097 [0.058, 0.131] & 266 & 0.650 [0.538, 0.776] & 0.244 [0.131, 0.403] & $-$0.001 [$-$0.045, 0.050]\\
JPEG 0.3 & 0.066 [0.037, 0.092] & 0.067 [0.037, 0.092] & 0.135 [0.077, 0.185] & 130 & 0.938 [0.881, 0.983] & 0.400 [0.190, 0.620] & 0.002 [$-$0.019, 0.028]\\
JPEG 1.4 & 0.167 [0.079, 0.244] & 0.123 [0.082, 0.168] & 0.127 [0.012, 0.229] & 287 & 0.927 [0.839, 0.992] & 0.268 [0.108, 0.488] & $-$0.078 [$-$0.191, 0.045]\\
\bottomrule
\end{tabular}
\end{table*}

\section{Self-twin test: all conditions}
\label{sec:s-i}

\begin{figure*}[!htb]
\centering
\includegraphics[width=\textwidth]{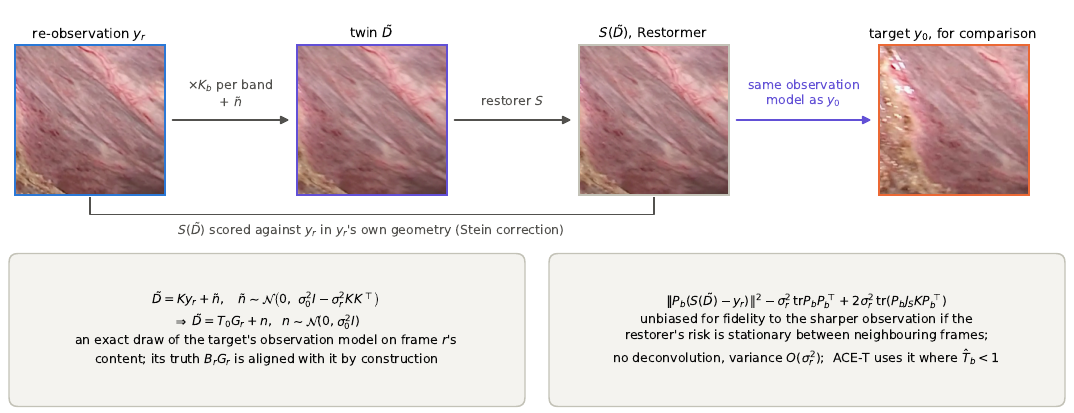}
\caption{The self-twin (exploratory extension), on the target of Figs.~1 and~2 of the main text. The sharp
re-observation $y_r$ is degraded per band by the relative transfer $K_b$ and given noise $\tilde n$, which yields a
twin $\tilde D$ that is an exact draw of the target's observation model on frame $r$'s content. The restorer is run on
the twin, and its output is scored against $y_r$ in $y_r$'s own geometry with a Stein correction (Proposition~4 of the
main text). The twin and the restorer output shown were computed on this target.}
\label{fig:s-twin}
\end{figure*}

Fig.~\ref{fig:s-twin} illustrates the self-twin on the target of Fig.~1 of the main text.

Table~\ref{tab:s-i-lap} gives consensus-pair accuracy and the own-truth Kendall $\tau$ for all estimators in all
conditions of the laparoscopic pool, and Table~\ref{tab:s-icrit-lap} the criteria as computed by the frozen script.
Tables~\ref{tab:s-i-pit} and~\ref{tab:s-icrit-pit} give the same for PitVis. The oracle of the twin's estimand
(oracle-T) is within 0.002 of ACE-T in every laparoscopic condition except JPEG at 1.4\,px, which is where the
validity criterion failed.

\begin{table*}[!htb]\centering\scriptsize
\caption{Self-twin test, laparoscopic pool: consensus-pair accuracy (H1) of the self-twin estimators and the comparators, and Kendall $\tau$ of each estimator against its own truth. Bold: highest consensus-pair accuracy in each condition among the ground-truth-free estimators; oracle-T, which computes the twin's estimand from the ground truth, is not ranked.}
\label{tab:s-i-lap}
\setlength{\tabcolsep}{2.5pt}
\begin{tabular}{l r ccccccccc c c c}
\toprule
Condition & $n$ & ACE-T & ACE-Tfull & oracle-T & ACE-D & ACE-S1 & OA-LPIPS & NA-LPIPS & DOV & OA-MSE & $\tau$ ACE-T & $\tau$ ACE-Tfull & $\tau$ ACE-D\\
\midrule
0.15\,px & 113 & \textbf{0.983} & 0.977 & 0.981 & 0.982 & 0.978 & 0.980 & 0.960 & 0.898 & 0.792 & 0.956 & 1.000 & 0.333\\
0.3\,px & 137 & 0.974 & 0.966 & 0.973 & 0.971 & 0.917 & \textbf{0.978} & 0.965 & 0.886 & 0.816 & 0.956 & 1.000 & 0.422\\
0.6\,px & 149 & 0.958 & 0.950 & 0.958 & 0.960 & 0.789 & 0.968 & \textbf{0.971} & 0.855 & 0.804 & 1.000 & 1.000 & 0.289\\
1.4\,px & 141 & 0.924 & 0.919 & 0.924 & 0.914 & 0.639 & 0.932 & \textbf{0.964} & 0.844 & 0.759 & 1.000 & 0.956 & $-$0.022\\
motion & 152 & 0.961 & 0.959 & 0.960 & 0.937 & 0.836 & 0.975 & \textbf{0.978} & 0.810 & 0.825 & 1.000 & 1.000 & 0.467\\
spatial & 152 & 0.953 & 0.948 & 0.954 & 0.954 & 0.791 & 0.968 & \textbf{0.971} & 0.852 & 0.802 & 1.000 & 1.000 & 0.333\\
JPEG 0.3 & 148 & \textbf{0.969} & 0.962 & 0.971 & 0.968 & 0.906 & 0.968 & 0.955 & 0.881 & 0.791 & 1.000 & 1.000 & 0.378\\
JPEG 1.4 & 143 & 0.812 & 0.829 & 0.834 & 0.778 & 0.514 & 0.859 & \textbf{0.915} & 0.806 & 0.600 & 0.822 & 0.956 & $-$0.022\\
\bottomrule
\end{tabular}
\end{table*}

\begin{table}[!htb]\centering\scriptsize
\caption{Laparoscopic pool: self-twin criteria as computed by the frozen script (99\% CIs, joint video bootstrap).}
\label{tab:s-icrit-lap}
\begin{tabular}{l l l}
\toprule
Criterion & Value & Result\\
\midrule
I1 (mean of four) & 0.017 [0.009, 0.024] & pass\\
I2, 0.6\,px & $-$0.002 [$-$0.010, 0.004] & fail\\
I2, 1.4\,px & 0.010 [$-$0.001, 0.022] & fail\\
I2, JPEG 1.4 & 0.033 [0.013, 0.057] & pass\\
I2, motion & 0.024 [0.011, 0.038] & pass\\
I3 (ACE-Tfull, JPEG 1.4) & 0.050 [0.025, 0.079] & pass\\
I4, 0.15\,px & 0.002 [$-$0.007, 0.007] & pass\\
I4, 0.3\,px & 0.003 [$-$0.003, 0.009] & pass\\
I4, spatial & $-$0.001 [$-$0.007, 0.004] & pass\\
I4, JPEG 0.3 & 0.001 [$-$0.005, 0.007] & pass\\
I5 (min. known-answer accuracy) & 1.000 (32 cells) & pass\\
I6 (min. own $\tau$) & 0.822 (JPEG 1.4, ACE-T) & fail\\
\bottomrule
\end{tabular}
\end{table}

\begin{table*}[!htb]\centering\scriptsize
\caption{Self-twin test, PitVis (descriptive): consensus-pair accuracy (H1) of the self-twin estimators and the comparators, and Kendall $\tau$ of each estimator against its own truth. Bold: highest consensus-pair accuracy in each condition among the ground-truth-free estimators; oracle-T, which computes the twin's estimand from the ground truth, is not ranked.}
\label{tab:s-i-pit}
\setlength{\tabcolsep}{2.5pt}
\begin{tabular}{l r ccccccccc c c c}
\toprule
Condition & $n$ & ACE-T & ACE-Tfull & oracle-T & ACE-D & ACE-S1 & OA-LPIPS & NA-LPIPS & DOV & OA-MSE & $\tau$ ACE-T & $\tau$ ACE-Tfull & $\tau$ ACE-D\\
\midrule
0.15\,px & 11 & 0.957 & 0.950 & 0.955 & 0.952 & 0.965 & \textbf{0.992} & 0.957 & 0.932 & 0.927 & 1.000 & 1.000 & 0.378\\
0.3\,px & 32 & 0.974 & 0.969 & 0.977 & 0.975 & 0.914 & \textbf{0.985} & 0.977 & 0.909 & 0.886 & 1.000 & 0.956 & 0.378\\
0.6\,px & 37 & 0.944 & 0.922 & 0.947 & 0.945 & 0.784 & 0.955 & \textbf{0.984} & 0.869 & 0.879 & 1.000 & 1.000 & 0.422\\
1.4\,px & 31 & 0.882 & 0.868 & 0.894 & 0.902 & 0.671 & 0.938 & \textbf{0.987} & 0.847 & 0.881 & 1.000 & 1.000 & 0.200\\
motion & 38 & 0.961 & 0.952 & 0.962 & 0.954 & 0.849 & 0.987 & \textbf{0.989} & 0.840 & 0.891 & 1.000 & 1.000 & 0.556\\
spatial & 37 & 0.945 & 0.922 & 0.947 & 0.950 & 0.782 & 0.951 & \textbf{0.984} & 0.873 & 0.878 & 1.000 & 1.000 & 0.422\\
JPEG 0.3 & 30 & 0.982 & 0.981 & 0.977 & \textbf{0.984} & 0.891 & 0.982 & \textbf{0.984} & 0.940 & 0.868 & 0.956 & 0.911 & 0.289\\
JPEG 1.4 & 33 & 0.805 & 0.788 & 0.831 & 0.750 & 0.618 & 0.827 & \textbf{0.913} & 0.761 & 0.713 & 0.956 & 0.822 & 0.022\\
\bottomrule
\end{tabular}
\end{table*}

\begin{table}[!htb]\centering\scriptsize
\caption{PitVis (descriptive): self-twin criteria as computed by the frozen script (99\% CIs, joint video bootstrap).}
\label{tab:s-icrit-pit}
\begin{tabular}{l l l}
\toprule
Criterion & Value & Result\\
\midrule
I1 (mean of four) & 0.011 [$-$0.002, 0.023] & fail\\
I2, 0.6\,px & $-$0.001 [$-$0.025, 0.026] & fail\\
I2, 1.4\,px & $-$0.019 [$-$0.042, 0.002] & fail\\
I2, JPEG 1.4 & 0.056 [0.020, 0.094] & pass\\
I2, motion & 0.007 [$-$0.004, 0.022] & fail\\
I3 (ACE-Tfull, JPEG 1.4) & 0.038 [$-$0.039, 0.099] & fail\\
I4, 0.15\,px & 0.005 [0.000, 0.015] & pass\\
I4, 0.3\,px & $-$0.001 [$-$0.012, 0.008] & fail\\
I4, spatial & $-$0.005 [$-$0.026, 0.012] & fail\\
I4, JPEG 0.3 & $-$0.002 [$-$0.010, 0.005] & fail\\
I5 (min. known-answer accuracy) & 1.000 (31 cells) & pass\\
I6 (min. own $\tau$) & 0.822 (JPEG 1.4, ACE-Tfull) & fail\\
\bottomrule
\end{tabular}
\end{table}

\section{Ablation, practical restorers and a same-reference control}
\label{sec:s-ablation}

These analyses reuse the frozen laparoscopic test runs of the fidelity test and are exploratory. Table~\ref{tab:s-ablation}
removes the components of ACE-D one at a time in every condition; the variants are formed offline from the same
per-entry quantities as ACE-D, and the ACE-D column reproduces the frozen report. Table~\ref{tab:s-practical} repeats
the fidelity-pair analysis without the deliberately degraded outputs (smoothing, copied texture), so that only
restorers a practitioner might deploy, and the unrestored frame, are compared. Table~\ref{tab:s-sameref} scores every
output by its MSE against the registered re-observation that ACE-D uses, on ACE-D's valid cells, from the same stored
per-entry energies and cross terms; it differs from ACE-D only in the estimator, and from warped MSE only in the
reference, its registration and the cells scored.

\begin{table}[!htb]\centering\scriptsize
\caption{Ablation of ACE-D on the laparoscopic test runs, all conditions (exploratory). Fidelity-pair accuracy (J1) and consensus-pair accuracy (H1). Target SURE: the target's own evidence only; $+$deconv.: its cross term divided by the estimated relative transfer; coherent only: the coherence-corrected re-observation term only; both terms combined with equal or inverse-variance (ACE-D) weights. Bold: highest accuracy in each condition for J1 and for H1 (ties in bold).}
\label{tab:s-ablation}
\setlength{\tabcolsep}{2.5pt}
\begin{tabular}{l r ccccc ccccc}
\toprule
 & & \multicolumn{5}{c}{J1} & \multicolumn{5}{c}{H1}\\
\cmidrule(lr){3-7}\cmidrule(lr){8-12}
Condition & $n$ & target SURE & $+$deconv. & coherent only & both, equal & ACE-D & target SURE & $+$deconv. & coherent only & both, equal & ACE-D\\
\midrule
0.15\,px & 113 & 0.941 & 0.950 & 0.950 & 0.952 & \textbf{0.953} & 0.978 & 0.981 & \textbf{0.984} & 0.981 & 0.982\\
0.3\,px & 137 & 0.820 & 0.897 & 0.842 & \textbf{0.903} & \textbf{0.903} & 0.917 & 0.970 & 0.938 & \textbf{0.972} & 0.971\\
0.6\,px & 149 & 0.652 & 0.868 & 0.698 & \textbf{0.872} & 0.870 & 0.789 & 0.959 & 0.837 & \textbf{0.961} & 0.960\\
1.4\,px & 141 & 0.574 & 0.878 & 0.628 & \textbf{0.882} & 0.880 & 0.639 & 0.912 & 0.700 & \textbf{0.916} & 0.914\\
motion & 152 & 0.782 & 0.907 & 0.823 & \textbf{0.912} & 0.908 & 0.836 & 0.936 & 0.879 & \textbf{0.941} & 0.937\\
spatial & 152 & 0.654 & 0.859 & 0.697 & \textbf{0.862} & \textbf{0.862} & 0.791 & 0.953 & 0.835 & \textbf{0.955} & 0.954\\
JPEG 0.3 & 148 & 0.824 & 0.921 & 0.861 & 0.923 & \textbf{0.924} & 0.906 & \textbf{0.968} & 0.937 & \textbf{0.968} & \textbf{0.968}\\
JPEG 1.4 & 143 & 0.519 & 0.814 & 0.599 & \textbf{0.822} & 0.814 & 0.514 & 0.778 & 0.608 & \textbf{0.788} & 0.778\\
\bottomrule
\end{tabular}
\end{table}

\begin{table*}[!htb]\centering\scriptsize
\caption{Practical restorers only (seven restorers and the unrestored frame; exploratory). Left: fidelity-pair accuracy (J1) of ACE-D and its difference from each protocol (99\% video-cluster bootstrap CI, 500 resamples). Right: share of targets on which the protocol's pick is within 10\% of the best achievable full-field MSE (near-best) among the practical outputs; bold: highest share in each condition.}
\label{tab:s-practical}
\setlength{\tabcolsep}{2.5pt}
\begin{tabular}{l c cccc ccc}
\toprule
 & \multicolumn{5}{c}{J1} & \multicolumn{3}{c}{near-best pick}\\
\cmidrule(lr){2-6}\cmidrule(lr){7-9}
Condition & ACE-D & $-$ OA-LPIPS & $-$ NA-LPIPS & $-$ OA-MSE & $-$ DOVCoh & ACE-D & OA-LPIPS & NA-LPIPS\\
\midrule
0.15\,px & 0.946 & 0.030 [0.015, 0.044] & 0.047 [0.031, 0.064] & 0.144 [0.121, 0.167] & 0.091 [0.057, 0.125] & 0.50 & \textbf{0.59} & 0.57\\
0.3\,px & 0.885 & 0.049 [0.026, 0.078] & 0.060 [0.039, 0.088] & 0.122 [0.098, 0.149] & 0.054 [0.018, 0.092] & \textbf{0.53} & 0.50 & 0.45\\
0.6\,px & 0.842 & 0.148 [0.101, 0.189] & 0.153 [0.107, 0.191] & 0.160 [0.124, 0.194] & 0.062 [0.017, 0.110] & \textbf{0.49} & 0.29 & 0.31\\
1.4\,px & 0.847 & 0.219 [0.181, 0.254] & 0.195 [0.160, 0.224] & 0.168 [0.126, 0.218] & 0.035 [$-$0.012, 0.077] & \textbf{0.58} & 0.18 & 0.26\\
motion & 0.896 & 0.047 [0.027, 0.067] & 0.045 [0.023, 0.067] & 0.088 [0.061, 0.123] & 0.146 [0.117, 0.178] & 0.49 & 0.71 & \textbf{0.79}\\
spatial & 0.835 & 0.136 [0.095, 0.181] & 0.145 [0.105, 0.184] & 0.157 [0.120, 0.190] & 0.058 [0.012, 0.106] & \textbf{0.45} & 0.30 & 0.30\\
JPEG 0.3 & 0.907 & 0.108 [0.079, 0.136] & 0.117 [0.087, 0.145] & 0.153 [0.123, 0.184] & 0.090 [0.050, 0.130] & \textbf{0.74} & 0.55 & 0.60\\
JPEG 1.4 & 0.724 & 0.203 [0.149, 0.257] & 0.174 [0.125, 0.225] & 0.215 [0.140, 0.267] & 0.030 [$-$0.031, 0.090] & \textbf{0.58} & 0.12 & 0.20\\
\bottomrule
\end{tabular}
\end{table*}

\begin{table*}[!htb]\centering\scriptsize
\caption{Same-reference control (post hoc). Fidelity-pair accuracy (J1) of MSE against the registered re-observation that ACE-D uses, on the same valid cells, without blur equalisation or coherence correction, next to ACE-D, warped MSE (OA-MSE) and OA-LPIPS; all ten outputs, and practical outputs only. Brackets: 99\% video-cluster bootstrap CI of ACE-D minus the same-reference MSE, 1000 resamples. Bold: highest accuracy in each condition within each set of outputs.}
\label{tab:s-sameref}
\setlength{\tabcolsep}{3pt}
\begin{tabular}{l cccc c cc c}
\toprule
 & \multicolumn{5}{c}{all ten outputs} & \multicolumn{3}{c}{practical outputs}\\
\cmidrule(lr){2-6}\cmidrule(lr){7-9}
Condition & ACE-D & same-ref.\ MSE & OA-MSE & OA-LPIPS & ACE-D $-$ same-ref. & ACE-D & same-ref.\ MSE & ACE-D $-$ same-ref.\\
\midrule
0.15\,px & \textbf{0.953} & 0.767 & 0.747 & 0.898 & 0.186 [0.150, 0.220] & \textbf{0.946} & 0.817 & 0.129 [0.099, 0.157]\\
0.3\,px & \textbf{0.903} & 0.743 & 0.731 & 0.857 & 0.160 [0.131, 0.190] & \textbf{0.885} & 0.774 & 0.111 [0.088, 0.138]\\
0.6\,px & \textbf{0.870} & 0.710 & 0.677 & 0.754 & 0.160 [0.137, 0.186] & \textbf{0.842} & 0.706 & 0.136 [0.105, 0.164]\\
1.4\,px & \textbf{0.880} & 0.730 & 0.680 & 0.657 & 0.150 [0.119, 0.182] & \textbf{0.847} & 0.725 & 0.122 [0.088, 0.161]\\
motion & \textbf{0.908} & 0.787 & 0.765 & 0.868 & 0.121 [0.093, 0.151] & \textbf{0.896} & 0.827 & 0.069 [0.039, 0.103]\\
spatial & \textbf{0.862} & 0.708 & 0.675 & 0.757 & 0.154 [0.126, 0.180] & \textbf{0.835} & 0.706 & 0.129 [0.099, 0.158]\\
JPEG 0.3 & \textbf{0.924} & 0.746 & 0.719 & 0.834 & 0.178 [0.153, 0.207] & \textbf{0.907} & 0.781 & 0.126 [0.099, 0.155]\\
JPEG 1.4 & \textbf{0.814} & 0.643 & 0.556 & 0.598 & 0.171 [0.124, 0.220] & \textbf{0.724} & 0.581 & 0.143 [0.080, 0.212]\\
\bottomrule
\end{tabular}
\end{table*}

\section{Evidence coverage and accuracy}
\label{sec:s-coverage}

This analysis reuses the same runs and is exploratory. Coverage is computed exactly as for the real-data audit, and
targets are split into quartiles of coverage within each condition, so that blur level does not confound the
comparison. Table~\ref{tab:s-coverage} shows that ACE-D's own accuracy does not depend on coverage, whereas the
target-only estimator ACE-S1 and OA-LPIPS lose accuracy as coverage rises. Coverage therefore indicates how much of a
verdict rests on the re-observation, which is where estimators without it fail, rather than how reliable the verdict
is. An earlier coverage definition in the design log, the share of entries that do not fall back to ACE-S1, was
replaced before any result was viewed, because it is close to one on nearly every target.

\begin{table}[!htb]\centering\scriptsize
\caption{Evidence coverage and accuracy (post hoc; laparoscopic test runs, quartiles of coverage within each condition, pooled over the eight conditions, 1135 targets). Coverage: share of field-of-view cell--band entries on which ACE-D draws on the re-observation. J1: fidelity-pair accuracy (bold: highest in each quartile). Brackets: 99\% video-cluster bootstrap CI, 1000 resamples. From the lowest to the highest quartile, ACE-D's advantage over OA-LPIPS grew by 0.053 [0.019, 0.088] and over ACE-S1 by 0.109 [0.064, 0.147].}
\label{tab:s-coverage}
\setlength{\tabcolsep}{3pt}
\begin{tabular}{l c ccc cc}
\toprule
Quartile & coverage & ACE-D & ACE-S1 & OA-LPIPS & ACE-D $-$ OA-LPIPS & ACE-D $-$ ACE-S1\\
\midrule
Q1 & 0.41 & \textbf{0.886} & 0.780 & 0.808 & 0.078 [0.052, 0.113] & 0.105 [0.082, 0.138]\\
Q2 & 0.72 & \textbf{0.898} & 0.719 & 0.773 & 0.125 [0.100, 0.151] & 0.179 [0.147, 0.206]\\
Q3 & 0.80 & \textbf{0.886} & 0.715 & 0.786 & 0.100 [0.077, 0.123] & 0.171 [0.140, 0.199]\\
Q4 & 0.88 & \textbf{0.885} & 0.671 & 0.754 & 0.131 [0.110, 0.153] & 0.214 [0.187, 0.239]\\
\bottomrule
\end{tabular}
\end{table}

\section{Accuracy of the relative transfer}
\label{sec:s-ktransfer}

This test was fixed in the design log before it was run and is exploratory, with no criterion. One sharp frame was
taken from each of ten development videos. The target was the frame blurred by a Gaussian of 0.9\,px with noise, and
the reference was the frame after a known transform, blurred by 0.35\,px with independent noise. The synthetic
transforms resample the frame bicubically. The estimate is the frozen pipeline: RAFT registration of the reference
onto the target, the validity masks, and the band-energy ratio of Section~4.4 of the main text. The true transfer of
each band is the square root of the ratio of the noise-free band energies of the two blurred, untransformed frames.
Table~\ref{tab:s-ktransfer} gives the error of the raw ratio on the attenuated bands. Errors after whole-pixel shifts
are at the level of no transform, and the error of about 0.02 after rotation, scaling and deformation has the same
sign as that after a half-pixel shift, which involves no geometry beyond interpolation. A brightness gain $g$ changes
the reference's band energies by $g^2$ and the estimate by about $1/g$, as stated before the run.

A second addendum, fixed before it was run, estimated $g$ as the square root of the ratio of the reference's to the
target's low-pass residual energy over registered cells, which the blur leaves intact, and divided the reference's
band energies by $g^2$. With the same frames, transforms and random streams, this reproduced the frozen errors exactly
and removed the brightness error, while leaving the geometric errors unchanged (Table~\ref{tab:s-ktransfer}). The same
gain, applied offline to the frozen outputs as a variant ACE-D-norm that also divides the cross term by $g$, did not
materially change the ranking accuracy on the laparoscopic test runs (all differences within one point, with every 99\%
interval including zero) and changed no real-data verdict (Table~\ref{tab:s-exposure}). The frozen estimator is therefore kept.

\begin{table}[!htb]\centering\scriptsize
\caption{Accuracy of the ground-truth-free relative transfer under known transforms of the reference (exploratory addenda fixed before the runs; one frame from each of ten development videos; target blur 0.9\,px, reference blur 0.35\,px). Error of $\sqrt{r_b}$ against the true transfer on the attenuated bands (true transfer 0.15--0.95): median over frames of the per-frame median, as frozen and after dividing the reference's band energies by the squared exposure gain estimated from the low-pass residual. Valid: share of field-of-view cells that pass registration and outlier checks. The share of unattenuated bands flagged as attenuated could not be assessed, because only one frame had bands with a true transfer above 0.98.}
\label{tab:s-ktransfer}
\begin{tabular}{l cc cc c}
\toprule
 & \multicolumn{2}{c}{as frozen} & \multicolumn{2}{c}{normalised} & \\
\cmidrule(lr){2-3}\cmidrule(lr){4-5}
Transform of the reference & $|$error$|$ & signed & $|$error$|$ & signed & valid\\
\midrule
none & 0.001 & 0.000 & 0.001 & 0.000 & 0.97\\
shift 1\,px & 0.001 & $-$0.001 & 0.001 & $-$0.001 & 0.91\\
shift 2\,px & 0.002 & $-$0.001 & 0.002 & $-$0.001 & 0.89\\
shift 0.5\,px & 0.033 & $-$0.024 & 0.033 & $-$0.024 & 0.94\\
rotation 2$^\circ$ & 0.017 & $-$0.013 & 0.016 & $-$0.013 & 0.83\\
rotation 5$^\circ$ & 0.018 & $-$0.014 & 0.018 & $-$0.014 & 0.77\\
rotation 10$^\circ$ & 0.019 & $-$0.014 & 0.019 & $-$0.014 & 0.73\\
scaling 0.90 & 0.021 & $-$0.014 & 0.021 & $-$0.013 & 0.83\\
scaling 0.95 & 0.020 & $-$0.014 & 0.019 & $-$0.014 & 0.88\\
scaling 1.05 & 0.018 & $-$0.014 & 0.018 & $-$0.014 & 0.66\\
scaling 1.10 & 0.017 & $-$0.014 & 0.017 & $-$0.014 & 0.61\\
deformation 1\,px & 0.016 & $-$0.013 & 0.016 & $-$0.013 & 0.83\\
deformation 2\,px & 0.016 & $-$0.013 & 0.016 & $-$0.013 & 0.82\\
deformation 4\,px & 0.018 & $-$0.015 & 0.018 & $-$0.016 & 0.82\\
gain 0.9 & 0.075 & 0.075 & 0.002 & 0.000 & 0.86\\
gain 1.1 & 0.047 & $-$0.047 & 0.016 & 0.016 & 0.83\\
\bottomrule
\end{tabular}
\end{table}

\begin{table}[!htb]\centering\scriptsize
\caption{Exposure-normalised variant (exploratory addendum fixed before the run). ACE-D-norm divides the reference's band energies by the squared exposure gain $g^2$, estimated from the low-pass residual over registered cells, and its cross term by $g$. Fidelity-pair (J1) and consensus-pair (H1) accuracy on the laparoscopic test runs, with the 99\% CI of ACE-D-norm minus ACE-D (500 resamples). On the real audit, $g$ had 10th/50th/90th percentiles 0.84/1.01/1.39 in laparoscopy and 0.85/1.00/1.43 in PitVis, and 0.93/1.00/1.09 in the simulated runs. ACE-D-norm rated smoothing and copied texture better than the identity on 0 of 350 laparoscopic and 0 of 48 PitVis targets, as ACE-D did, and agreed with ACE-D on the sign of Real-ESRGAN against the identity on 100\% and 100\% of targets.}
\label{tab:s-exposure}
\setlength{\tabcolsep}{3pt}
\begin{tabular}{l cc c cc c}
\toprule
 & \multicolumn{3}{c}{J1} & \multicolumn{3}{c}{H1}\\
\cmidrule(lr){2-4}\cmidrule(lr){5-7}
Condition & ACE-D & norm & difference & ACE-D & norm & difference\\
\midrule
0.15\,px & 0.953 & 0.955 & 0.002 [$-$0.006, 0.010] & 0.982 & 0.984 & 0.002 [$-$0.004, 0.009]\\
0.3\,px & 0.903 & 0.898 & $-$0.005 [$-$0.011, 0.001] & 0.971 & 0.970 & $-$0.001 [$-$0.007, 0.003]\\
0.6\,px & 0.870 & 0.860 & $-$0.010 [$-$0.022, 0.000] & 0.960 & 0.953 & $-$0.007 [$-$0.018, 0.001]\\
1.4\,px & 0.880 & 0.874 & $-$0.006 [$-$0.019, 0.005] & 0.914 & 0.913 & $-$0.001 [$-$0.011, 0.006]\\
motion & 0.908 & 0.904 & $-$0.004 [$-$0.013, 0.004] & 0.937 & 0.932 & $-$0.005 [$-$0.012, 0.002]\\
spatial & 0.862 & 0.856 & $-$0.006 [$-$0.017, 0.005] & 0.954 & 0.950 & $-$0.004 [$-$0.012, 0.002]\\
JPEG 0.3 & 0.924 & 0.922 & $-$0.002 [$-$0.011, 0.009] & 0.968 & 0.967 & $-$0.001 [$-$0.011, 0.008]\\
JPEG 1.4 & 0.814 & 0.808 & $-$0.006 [$-$0.021, 0.005] & 0.778 & 0.771 & $-$0.007 [$-$0.020, 0.006]\\
\bottomrule
\end{tabular}
\end{table}

\section{Compression diagnosis}
\label{sec:s-codec}

This analysis was carried out after the test, on development data, and is exploratory. Table~\ref{tab:s-h264} shows
that lossy coding collapses the noise estimate and that, under H.264 at the bit rate of Cholec80, the coding error
exceeds the sensor noise from the second-finest pyramid scale onwards. On the development runs at JPEG 1.4\,px, a
per-band rescaling of the twin's Stein term, fitted against the twin's own truth, explained 98.5\% of the variance of
its restorer-dependent bias across the ten outputs. The fitted scales (5--12 in the fine and middle bands) were close
to the ratio of the true noise variance to its median estimate on these runs (1.79/0.16). Two ground-truth-free rules were tried to recover
the scale. A per-band noise floor, the 10th percentile of cell band energy over the field of view, failed because
coarse bands carry signal, which drove the own-truth $\tau$ of the full twin to 0.16--0.60. White noise at a robust
level taken from the noise floor of the middle scales removed the underestimate in the middle bands but overcorrected
the finest ones, reversing the bias for Wiener deconvolution at JPEG 1.4\,px ($-0.041$ to $+0.049$) and lowering the
own-truth $\tau$ at JPEG 0.3\,px from 1.000 to 0.956. In the finest bands the remaining error is the codec's removal of
content, which the decoded frames do not reveal; a fix would therefore need a model of the codec rather than of the
noise. No revised estimator was tested.

\begin{table}[!htb]\centering\scriptsize
\caption{Noise estimate and decoded error under compression (12 development clips per level). The error energy against the pre-codec frame is given per pyramid scale, fine to coarse, relative to the sensor noise without a codec. True luma noise variance: 1.79.}
\label{tab:s-h264}
\setlength{\tabcolsep}{3pt}
\begin{tabular}{l l c c c c c c c}
\toprule
Blur & Codec & noise est. & s1 & s2 & s3 & s4 & s5 & s6\\
\midrule
1.4\,px & none & 1.79 & 1.00 & 1.00 & 1.00 & 1.00 & 1.00 & 1.00\\
1.4\,px & JPEG q90 & 0.17 & 0.33 & 1.12 & 1.53 & 1.50 & 1.57 & 1.72\\
1.4\,px & H.264 0.29 bpp & 0.45 & 0.53 & 1.55 & 3.00 & 4.52 & 5.27 & 6.22\\
0.3\,px & none & 3.12 & 1.00 & 1.00 & 1.00 & 1.00 & 1.00 & 1.00\\
0.3\,px & JPEG q90 & 0.86 & 1.48 & 1.91 & 1.70 & 1.52 & 1.61 & 1.77\\
0.3\,px & H.264 0.29 bpp & 0.99 & 1.79 & 4.27 & 6.23 & 8.26 & 9.63 & 10.91\\
\bottomrule
\end{tabular}
\end{table}

The H.264 bit-rate sweep (Table~\ref{tab:s-h264sweep}) was fixed in the design log before it was run. It repeats the
laparoscopic 0.6\,px run of the fidelity test with the same clips, blur tracks, noise and seed, and differs only in
that each degraded clip is encoded with libx264 before the restorers and estimators see it. The reading fixed in
advance was that compression up to a given CRF lies within ACE-D's operating range at 0.6\,px if ACE-D's fidelity-pair
advantage over OA-LPIPS stays above zero up to that CRF; it did so at every rate tested. Targets are selected and
excluded on the coded clips, so the target sets differ between rates and the comparison across rates is descriptive.

\begin{table*}[!htb]\centering\scriptsize
\caption{H.264 bit-rate sweep on the 0.6\,px laparoscopic test clips (exploratory addendum fixed before the run). The same clips, blur and noise as the confirmatory 0.6\,px run, encoded with libx264 (yuv420p, preset medium) after degradation. Bits per pixel and the luma noise estimate are medians over clips. J1: fidelity-pair accuracy and ACE-D's difference from each protocol; J1, band: the same against the per-band error truth; J2: share of fidelity--perception disagreement pairs on which a protocol sides with the MSE truth; J3: consensus-pair difference from OA-LPIPS. Brackets: 99\% video-cluster bootstrap CI, 2000 resamples. Targets are those passing the frozen exclusions after coding.}
\label{tab:s-h264sweep}
\setlength{\tabcolsep}{2.4pt}
\resizebox{\textwidth}{!}{%
\begin{tabular}{l rr r c ccc c cc c}
\toprule
 & & & & \multicolumn{4}{c}{J1} & J1, band & \multicolumn{2}{c}{J2} & J3\\
\cmidrule(lr){5-8}\cmidrule(lr){9-9}\cmidrule(lr){10-11}\cmidrule(lr){12-12}
Codec & bpp & noise & $n$ & ACE-D & $-$ OA-LPIPS & $-$ NA-LPIPS & $-$ OA-MSE & $-$ OA-LPIPS & ACE-D & OA-LPIPS & $-$ OA-LPIPS\\
\midrule
none & -- & 2.17 & 149 & 0.870 & 0.116 [0.080, 0.153] & 0.127 [0.091, 0.162] & 0.193 [0.166, 0.224] & 0.064 [0.033, 0.097] & 0.677 & 0.174 & $-$0.008 [$-$0.023, 0.007]\\
CRF 18 & 0.255 & 0.73 & 137 & 0.890 & 0.170 [0.136, 0.208] & 0.177 [0.144, 0.210] & 0.249 [0.210, 0.282] & 0.102 [0.065, 0.139] & 0.835 & 0.171 & $-$0.012 [$-$0.036, 0.013]\\
CRF 23 & 0.127 & 0.58 & 137 & 0.898 & 0.142 [0.105, 0.182] & 0.144 [0.111, 0.177] & 0.240 [0.203, 0.276] & 0.071 [0.034, 0.110] & 0.899 & 0.325 & $-$0.006 [$-$0.038, 0.022]\\
CRF 28 & 0.066 & 0.47 & 128 & 0.896 & 0.111 [0.074, 0.148] & 0.116 [0.087, 0.146] & 0.201 [0.168, 0.232] & 0.041 [0.008, 0.075] & 0.912 & 0.509 & $-$0.031 [$-$0.057, $-$0.003]\\
CRF 35 & 0.027 & 0.34 & 131 & 0.890 & 0.068 [0.038, 0.099] & 0.063 [0.033, 0.093] & 0.141 [0.111, 0.174] & $-$0.015 [$-$0.043, 0.011] & 0.859 & 0.622 & $-$0.065 [$-$0.100, $-$0.041]\\
\bottomrule
\end{tabular}}
\end{table*}

Because targets are selected and excluded on the coded frames, the target sets differ between rates, and only 21
targets were selected at every rate and without a codec. Table~\ref{tab:s-h264common} repeats the main comparisons on
these targets (post hoc). The advantage over OA-LPIPS narrows at CRF 35 on them too, where its interval includes zero
with this small sample, while the advantage over warped MSE stays above zero at every rate.

\begin{table}[!htb]\centering\scriptsize
\caption{H.264 sweep restricted to the targets present at every rate and without a codec (post hoc). J1: fidelity-pair accuracy of ACE-D and its difference from each protocol; J3: consensus-pair difference from OA-LPIPS. Brackets: 99\% video-cluster bootstrap CI, 1000 resamples.}
\label{tab:s-h264common}
\setlength{\tabcolsep}{2.5pt}
\begin{tabular}{l r c ccc c}
\toprule
Codec & $n$ & ACE-D & $-$ OA-LPIPS & $-$ NA-LPIPS & $-$ OA-MSE & J3 $-$ OA-LPIPS\\
\midrule
none & 21 & 0.892 & 0.179 [0.094, 0.267] & 0.157 [0.071, 0.223] & 0.268 [0.195, 0.335] & 0.040 [$-$0.008, 0.099]\\
CRF 18 & 21 & 0.884 & 0.214 [0.110, 0.309] & 0.200 [0.103, 0.280] & 0.282 [0.205, 0.354] & 0.024 [$-$0.050, 0.103]\\
CRF 23 & 21 & 0.906 & 0.208 [0.112, 0.303] & 0.188 [0.098, 0.268] & 0.294 [0.214, 0.375] & 0.031 [$-$0.042, 0.129]\\
CRF 28 & 21 & 0.883 & 0.153 [0.062, 0.254] & 0.116 [0.053, 0.187] & 0.222 [0.165, 0.272] & 0.012 [$-$0.048, 0.092]\\
CRF 35 & 21 & 0.857 & 0.050 [$-$0.013, 0.114] & 0.027 [$-$0.043, 0.104] & 0.091 [0.022, 0.159] & $-$0.088 [$-$0.186, $-$0.016]\\
\bottomrule
\end{tabular}
\end{table}

\section{Implementation details}
\label{sec:s-impl}

\paragraph{Pyramid and cells}
All estimators use a complex steerable pyramid with 8 scales, centred at $0.45\cdot2^{-j/2}$\,cycles/px for
$j=0,\dots,7$, 6 orientations and a low-pass residual, giving 49 entries per cell. Cells are 32\,px. Band energies are
cell means of squared coefficient magnitudes; the low-pass energy is halved so that bands and residual follow the
same pixel-energy convention.

\paragraph{Noise}
The luma noise variance is the median of Immerk{\ae}r estimates over every 15th frame of a clip. The Monte-Carlo
divergence probe uses $\delta=0.5$ and channel-independent Gaussian noise at that variance.

\paragraph{Registration and validity}
References are registered to the target with RAFT on the degraded frames. A pixel is valid if its forward--backward
error is below 1.5\,px, and a cell if at least 75\% of its pixels are valid and its low-band, blur-equalised
discrepancy does not exceed the frame median by more than three robust standard deviations.

\paragraph{Relative transfer}
For each band, $r_b$ is the ratio of summed noise-corrected energies of target and reference over valid cells, with a
delta-method standard error over cells. $T_b=\sqrt{r_b}$ is used only if $r_b+2\,\mathrm{SE}<1$; otherwise $T_b=1$.

\paragraph{Restorers and known answers}
Restormer (motion and defocus) and Real-ESRGAN use their public weights without fine-tuning. Wiener deconvolution
uses a Gaussian kernel at the estimated blur, at half of it and at 1.5 times it. Gaussian smoothing uses a standard
deviation of 1.5\,px. The hallucinator inserts band-pass texture from an unrelated Cholec80 video at the band energy
of the registered reference. The phase scramblers keep each band's local energy and replace its phase with a smooth
random field, at scales 3--5 and 0--2 of the pyramid.

\paragraph{Compute}
On one RTX~5070 GPU, the complete per-target protocol took a median of 16\,s (interquartile range 13--23\,s), with each
restorer run on the target, its probe, the twin and the twin's probe.

\end{document}